\documentclass[11pt,a4paper]{article}
\usepackage[margin=24mm]{geometry}
\usepackage[T1]{fontenc}
\usepackage{amsmath,amsthm,newtxtext,newtxmath,microtype,enumitem,xcolor}
\usepackage[bookmarks=false,colorlinks,linkcolor=teal,citecolor=teal,urlcolor=teal,pdftitle={Minimum-cost perfect matchings with forbidden sums}]{hyperref}
\usepackage[capitalize,noabbrev]{cleveref}
\setlist{leftmargin=*,itemsep=2pt,topsep=4pt}
\newtheorem{theorem}{Theorem}[section]
\newtheorem{lemma}[theorem]{Lemma}
\theoremstyle{definition}
\newtheorem{problem}{Problem}
\crefname{problem}{Problem}{Problems}
\newcommand{\Ga}{\Gamma}
\newcommand{\F}{\mathbb F}
\newcommand{\Z}{\mathbb Z}
\newcommand{\Q}{\mathbb Q}
\newcommand{\spn}{\operatorname{span}}
\newcommand{\rk}{\operatorname{rank}}
\newcommand{\adj}{\operatorname{adj}}
\newcommand{\tr}{\operatorname{tr}}
\newcommand{\diag}{\operatorname{diag}}
\newcommand{\pf}{\operatorname{Pf}}

\newcommand{\ipt}{^{-\mathsf T}}
\newcommand{\T}{^{\mathsf T}}
\newcommand{\sg}{\operatorname{sgn}}
\newcommand{\1}{\mathbf1}
\newcommand{\tq}{\widetilde q}
\newcommand{\eps}{\varepsilon}
\newcommand{\sym}{\mathbin{\triangle}}
\newcommand{\C}{\mathbb C}

\newcommand{\KK}{\mathbb K}
\newcommand{\LL}{\mathbb L}
\title{Minimum-cost perfect matchings with forbidden sums}
\author{Yu Gu\thanks{Department of Computer Science, Columbia University, New York, NY, USA. \href{mailto:yu.gu@columbia.edu}{\texttt{yu.gu@columbia.edu}}}
  \and Simin You\thanks{Independent Researcher. \href{mailto:you.simin@gmail.com}{\texttt{you.simin@gmail.com}}}
  \and Ruijia Zhang\thanks{Department of Electrical and Computer Engineering, The University of Hong Kong, Hong Kong SAR, China. \href{mailto:ruijiaz@connect.hku.hk}{\texttt{ruijiaz@connect.hku.hk}}}}
\hypersetup{pdfauthor={Yu Gu, Simin You, Ruijia Zhang}}
\date{December 2026}
\begin{document}
\maketitle
\begin{abstract}
The edges of a graph have signed rational costs and labels in an arbitrary abelian group. Given a finite set $F$ of forbidden sums, a perfect matching is \emph{$F$-avoiding} if the sum of its labels lies outside $F$. For each fixed $|F|$, we give a deterministic polynomial-time algorithm that finds a cheapest $F$-avoiding perfect matching in a general graph or reports infeasibility.
\end{abstract}

\section{Introduction}\label{sec:intro}
Our starting point was \emph{Exact Matching}, introduced by Papadimitriou and Yannakakis~\cite{py}. The edges of a graph are red or blue. Can we decide in deterministic polynomial time whether some perfect matching uses exactly $d$ red edges? Mulmuley et al.~\cite{mvv} gave a randomized parallel algorithm. Deterministic polynomial-time algorithms are known for several graph classes, including complete multipartite graphs and unit interval graphs~\cite{dense}. For general graphs on $n$ vertices, Goel~\cite{goel} gave a deterministic algorithm running in time $2^{n^{o(1)}}$.

What if we forbid a few red edge counts? Label red edges $1$ and blue edges $0$, so the label sum counts red edges. More generally, let the labels lie in an abelian group $\Ga$ and let $F\subseteq\Ga$ be finite. Write $c(X)$ and $\gamma(X)$ for the total cost and label sum of an edge set $X$. We call $X$ \emph{$F$-avoiding} if $\gamma(X)\notin F$.

\begin{problem}\label{prob:main}
\textnormal{(Minimum-cost perfect matching with forbidden sums)}
Given an undirected loopless multigraph $G=(V,E)$, rational edge costs $c_e$, labels $\gamma_e$ in an abelian group $\Ga$ and a finite set $F\subseteq\Ga$, find a perfect matching $X$ minimizing $c(X)$ subject to $\gamma(X)\notin F$, or report infeasibility.
\end{problem}

\begin{theorem}\label{thm:main}
For fixed $k=|F|$, \cref{prob:main} admits a deterministic polynomial-time algorithm.
\end{theorem}

Costs have binary numerators and positive binary denominators. In the possibly infinite group, addition, negation and equality tests each cost one operation. We prove polynomial time separately for each $k$, without computing the degree from $k$.

El Maalouly et al.~\cite{parity} gave a deterministic polynomial-time algorithm to find a perfect matching with a prescribed parity of the red edge count. We can minimize cost subject to the same condition by taking labels modulo two and forbidding the other parity. More generally, we can prescribe a residue modulo any fixed $q\ge 2$ by forbidding $q-1$ residues. For $|V|=2t$ and $0\le d\le t$, we can prescribe $d$ by forbidding the other $t$ counts in $\{0,\ldots,t\}$. The theorem gives no polynomial bound for this growing list.

\paragraph{Forbidden sums.}
H\"orsch et al.~\cite{hims} studied $F$-avoiding bases and common bases of group-labeled matroids. Their Theorem~3.11 gives a minimum-cost perfect matching of nonzero sum in bipartite graphs, where the degree constraints on the two sides define two partition matroids. To forbid a sum $a$, subtract $a$ from the label of each edge at a fixed vertex.

For each fixed finite abelian group, Bodine and Kerger~\cite{bk} gave a deterministic strongly polynomial algorithm for finding a minimum-cost bipartite perfect matching of prescribed sum. In \cref{sec:bip} we use their covering lemma to reduce the bipartite case of \cref{prob:main} to prescribed sums in groups of order bounded in terms of $k$.

For general graphs and $F=\{0\}$, feasibility has a simple interpretation~\cite{hims}. Extend the labels linearly to a homomorphism $\Z^E\to\Ga$. There is a perfect matching of nonzero sum if and only if this map is nonzero on the lattice generated by the incidence vectors of perfect matchings. Lov\'asz~\cite{lov} characterized this lattice.

For a single matroid, Garamv\"olgyi et al.~\cite{gm} proved the proximity conjecture of H\"orsch et al.~\cite{hims} for $k\le 4$. If an $F$-avoiding basis exists, every basis can be made $F$-avoiding by replacing at most $k$ elements. For perfect matchings even one forbidden sum can force us to replace every edge. On an even cycle, label one edge $1$ and the others $0$. The two perfect matchings are disjoint and only one avoids zero.

\paragraph{Distinct costs and distinct sums.}
El Maalouly et al.~\cite{ell} showed how to find a perfect matching of the $\ell$th smallest distinct cost in polynomial time for fixed $\ell$, even for binary integer costs. When labels equal costs, it suffices to inspect the first $k+1$ distinct costs. With independent labels, even the first permitted sum can occur exponentially late in this ordering.

Take $s+1$ disjoint pairs of vertices, indexed by $i=0,\ldots,s$. Join pair $i$ by two parallel edges of costs $0$ and $2^i$. Give the edge of cost $2^s$ label $1$ and all other edges label $0$. For $F=\{0\}$ the cheapest permitted matching costs $2^s$, and every integer from $0$ to $2^s-1$ occurs as the cost of a forbidden matching.

\paragraph{The algorithm.}
We order the distinct sums by the minimum cost of a perfect matching attaining each sum. We list a cheapest perfect matching for each of the first $k+1$ sums, or for all sums if fewer occur. The first permitted entry is optimal. If all are forbidden, the list is exhaustive.

A single alternating cycle can be long, but we can bound the number of cycles. Break cost ties as in \cref{sec:pre}. Let $M$ be a cheapest perfect matching ignoring labels and $X$ a cheapest permitted one. On each cycle of $M\sym X$ the edges of $M$ cost less than those of $X$, since otherwise we could improve $M$. Starting from $X$, revert these cycles to $M$ one at a time. Every step gives a cheaper matching, hence a forbidden sum. If a sum repeats, reverting just the intervening cycles in $X$ gives a cheaper matching of the same sum as $X$. Thus there are at most $k$ cycles.

The recursion uses the same argument to bound the number of disjoint improvements. We seek a cut crossed by few edges of the desired matching. Guessing those edges separates the two sides. A split makes progress if each side admits fewer disjoint improvements.

Otherwise we trim the graph to leave fewer sums near the minimum. We compare two matchings that leave the same vertices unmatched. In the two symmetric differences with a reference perfect matching, the paths pair up these vertices, possibly in different ways. We require the first difference to have no cycles. We show that suitable group characters cancel the path contributions. The cycles are disjoint, so we can flip them together in the reference matching.

We assemble the algorithm in \cref{sec:algorithm}, deferring the bipartite case to \cref{sec:bip} and the path comparison to \cref{sec:linkages,sec:layers,sec:packing,sec:generic,sec:forms,sec:weighted}. Characters and field extensions enter only the proof.

\section{Preliminaries}\label{sec:pre}
Ordinary optimization ignores labels. Unmatched vertices are \emph{holes}. Write $\delta(U)$ for the cut of $U$ and call either side a \emph{shore}. Paths and cycles are simple unless stated otherwise.

A \emph{position} is an edge of a reference perfect matching $M$ together with its endpoints, called \emph{mates}. If just one edge of $M$ crosses a shore, its endpoint inside is the \emph{port}. Subtracting vertex potentials $p_u+p_v$ on each edge $uv$ translates all sums equally at fixed holes, so we can normalize labels on $M$ to zero. An \emph{alternating cycle} alternates between edges on and off $M$, possibly just two parallel edges. Its \emph{gain} is the label change on flipping it.

\paragraph{Costs and duals.}
For $m=|E|$, multiply costs by $2^m$ times the product of their denominators, then add $2^{i-1}$ to edge $i=1,\ldots,m$. This breaks all edge-set ties without reversing strict comparisons. Perturb only at the root.

We use the same optimization problem for ordinary matchings and for path tests. Replace each edge by opposite arcs of equal cost and possibly add sources and sinks. We seek a minimum-cost \emph{even factor} (vertex-disjoint paths and even cycles) with indegree one except at sources and outdegree one except at sinks. Keep a cheapest edge per parallel class and maximize the weight with arc weights $C-c_e$, where $C=1+2\sum_e|c_e|$ over arcs. This maximizes cardinality first, so a missing degree certifies infeasibility. Every odd cycle has an equal-weight reverse. Hence Takazawa's algorithm gives an optimum and its dual in polynomial time by Theorem~4.3 and Section~5 of~\cite{tak}.

In the dual of Kir\'aly and Makai~\cite{km}, given in (2.6)--(2.8) of~\cite{tak}, write $C-y^+,-y^-$ for the outgoing and incoming prices from the degree variables $y^+,y^-$. Each arc $uv$ costs at least the sum of its two prices minus $\sum_{B\supseteq\{u,v\}}\beta_B$. The odd sets with $\beta_B>0$ are laminar and induce strongly connected symmetric subgraphs, hence exclude sources and sinks for $|B|>1$. The optimum is the sum of required degree prices minus $\sum_B(|B|-1)\beta_B$. Restore omitted parallel arcs by increasing slack by their cost excess.

Without extra vertices the optimum is twice the minimum perfect matching cost, by doubling or taking cheaper alternating halves. Averaging opposite inequalities gives a matching dual with cut prices $\lambda_B=\beta_B/2$ and vertex prices equal to the degree price averages minus $\sum_{B\ni v}\lambda_B$.

\paragraph{Tutte matrix.}
Give each edge an independent variable $z_e$ over a field. In the alternating Tutte matrix $K$~\cite{tutte}, each entry above the diagonal is the sum of the corresponding edge variables. Its Pfaffian is the signed sum of matching monomials, one per perfect matching even in characteristic two. Order vertices in reference pairs and put $R=-K^{-1}$. For a union $I$ of positions and $\partial_e=\partial/\partial z_e$,
\begin{equation}\label{eq:inverse}
 (\pf K)\pf R[I,I]=\pf K[\overline I,\overline I],
 \qquad
 \partial_e R=R(\partial_e K)R.
\end{equation}
Indeed the complementary block is invertible by the reference matching. Its Schur complement has negative inverse $R[I,I]$ with reciprocal Pfaffian, and permuting pairs preserves sign. We take $\pf\varnothing=1$. Each off-diagonal entry is a signed two-hole Pfaffian divided by $\pf K$, by cofactor expansion. Jacobi's identity gives every minor of $R$ as a signed complementary minor of $K$ divided by $\det K$.

\section{The recursive search}\label{sec:problem}

For the analysis of one call, fix a \emph{witness} $X$, one of the list entries of \cref{sec:intro}. Use vertex potentials to make the labels and perturbed costs zero on each edge of the ordinary optimum $M$. Put $z=\gamma(X)$, $W=c(X)$ and let $F'$ consist of the sums attained more cheaply. Thus $z\notin F'$ and $|F'|\le k$. Call $X$ \emph{ordinary} if $X=M$. We retain $F'$ under contractions preserving $M,X$ and lifting every perfect matching with its cost and sum.

At fixed holes \emph{prune} to the cheapest matchings for the first $k+1$ sums, or all sums if fewer occur. Every restriction of $X$ survives at its \emph{true holes}, the vertices matched outside the part by $X$. Restoring the exterior would otherwise give a cheaper matching of sum $z$ or $k+1$ distinct sums in $F'$. Prune after each merge, including completion costs and labels, and undo translations on return.

\paragraph{Why the recursion stops.}
An \emph{improvement} on $S$ replaces the edges of $X$ internal to $S$ more cheaply at fixed coverage. Let $p_X(S)$ be the maximum number of disjoint subsets of $S$ admitting improvements. Applying $p=p_X(V)$ such improvements successively gives $p$ distinct sums in $F'$, since a zero-gain block would improve $X$ at its own sum. Thus $p\le k$. Each cycle of $M\sym X$ can be reverted at a saving by uniqueness of $M$, so there are at most $p$ cycles.

At depth $i$ starting at zero put $\eta=1/(2H_0^i)$ and $\eps=1/H_0^{i+1}$ for a sufficiently large integer $H_0$ depending only on $k$. Thus $\eta$ in every child equals the parent's $\eps/2$. For $W>0$ define the \emph{cheap spectrum} $\mathcal S=\{\gamma(Y):Y\text{ perfect},\ c(Y)\le\eta W\}\subseteq F'$ and let $u$ be its size before contraction. Both $p,u$ lie in $[1,k]$ since $M$ supplies an improvement and a cheap sum.

One trial for $X$ will decrease $(p,u)$ lexicographically in every child with a nonordinary witness. A \emph{split} in \cref{sec:intervals} recurses on pieces of smaller $p$. A \emph{trim} keeps whole positions at the true holes, so cannot increase $p$, and decreases $u$. Thus the search can stop at depth $k^2$ without knowing $X,F'$ or either count.

\subsection{Alternating paths and costs}\label{sec:cost}

A \emph{strip} is an alternating path $t_1,s_1,\ldots,t_n,s_n$ with $t_is_i\in M$. Its \emph{layers} are the $t$ and $s$ vertices. A \emph{triple} consists of an internal vertex and its two neighbors. A \emph{substrip} takes consecutive whole positions and the joining edges. The \emph{shift} of a strip uses its nonmatching edges and $M$ elsewhere, leaving the ends exposed.

A \emph{linkage} pairs two equal-sized sets in any order by vertex-disjoint paths (trivial at common terminals), with a doubled perfect matching elsewhere. Count both copies in the cost. For disjoint terminal sets, alternating along paths and splitting doubled edges gives two matchings whose holes partition the terminals.

Fix a laminar optimal matching dual with vertex prices $\pi_v$, positive odd cut prices $\lambda_U$ and slacks $s_e\ge0$. Thus $c_{uv}=\pi_u+\pi_v+\sum_{U:uv\in\delta(U)}\lambda_U+s_{uv}$ and $M$ crosses each priced cut once. For a matching $Y$ with holes $H_Y$ set $a_v=\pi_v+\sum_{U\ni v}\lambda_U$ and
\begin{equation}\label{eq:d}
 d(Y)=c(Y)+\sum_{v\in H_Y}a_v
 =s(Y)+\sum_U\lambda_U\big(|Y\cap\delta(U)|+|H_Y\cap U|-1\big),
\end{equation}
where $s(Y)$ sums slacks and parity makes every bracket nonnegative. Use the $d$-value of the shift for a strip and that of the flip from $M$ for an alternating cycle. These values add over components of $M\sym Y$, since $d(Y)=\widehat c(Y)-\widehat c(M)$ for $\widehat c_{uv}=c_{uv}-a_u-a_v$.

\subsection{Comparing matchings at fixed holes}\label{sec:fixed}
Partition each strip into nonempty intervals of positions called \emph{units}. For a size-$r$ linkage between lists try all choices of $r$ terminals from each. For fixed terminals use \cref{sec:pre}. Delete common terminals and attach a private source to each remaining start and a private sink to each remaining end by free arcs. On each even cycle double the cheaper alternating half.

\begin{lemma}\label{lem:strip}
For fixed $k\ge1$ there are integers $r\ge1,C_*\ge2$ and for each $n\ge r$ an integer $R_b$ with the following property. In the setting of \cref{sec:problem} let $0<C_*L\le\eta W$. Suppose disjoint strips satisfy $|a_v|\le L/4$ at their vertices. Suppose also that subtracting opposite potentials on mates, of magnitude at most $L/4$, makes all strip edges free and gives the following linkage condition. Between any two lists of $n$ vertices each from $2n$ distinct units, there is a size-$r$ linkage of cost at most $L$.

From the costed graph, $M$, a rational dual as above and rational $L$ alone one can enumerate in polynomial time for fixed $k,n$ a family of sets $\Omega$ of positions with $|a_v|\le L$ at both ends. For some $\Omega$ at most $R_b$ units per strip meet its complement. There exist marks on vertices in this $\Omega$ such that
\begin{enumerate}
\item every $R_b$ consecutive units wholly in $\Omega$ contain a mark on each layer,
\item if matchings $Y,Y'$ agree with $M$ outside $\Omega$ and have the same holes, all marked, then
\[
 \gamma(Y')-\gamma(Y)\in F'-z \quad\Longrightarrow\quad
 \gamma(Y')-\gamma(Y)\in\mathcal S
\]
provided the paths of $M\sym Y$ and $M\sym Y'$ each have $d$-value at most $100L$, $M\sym Y$ has no cycles and the cycles of $M\sym Y'$ have total cost at most $2L$.
\end{enumerate}
\end{lemma}
Condition~2 bounds the cheap spectrum after a trim. The algorithm only needs the list of sets $\Omega$.

\section{The interval algorithm}\label{sec:intervals}

Suppose $W>0$. Index the positions $m_i=t_i s_i$, ordering them on each \emph{difference cycle} of $M\sym X$ so $x_i=s_it_{i+1}\in X$. A binary test on positions cuts one edge of $X$ per change around the cycles. We can \emph{guess} boundedly many crossings by enumeration. Bounds may depend on $k$ and the depth.

\paragraph{Splitting at a cut.}
Call a set \emph{ordinary} if it admits no improvement, and a cut \emph{saturated} if $M,X$ each cross it once. Record every dual cut, expanding contractions. Guess one crossing of $X$ and recurse on both shores with its ends deleted. Unless such a split lowers both counts, every recorded saturated cut has a shore of count $p$, leaving the other ordinary.

Try all roots of each laminar inclusion tree with vertex leaves. Some root makes every outward saturated shore ordinary. Indeed, subtrees on sides of count $p$ meet pairwise since disjoint sides give $2p$ improvements. From any initial root a deepest subtree top belongs to all. An ordinary shore contains no difference cycle, so a saturated one splits a common edge or meets the difference in one odd interval with its port at one end.

\paragraph{Contraction.}
Use disjoint ordinary saturated shores as cells, adding singletons. Contract each cell, charging each intercell edge the costs and labels of ordinary minima in its two cells missing the incident endpoints. Omit impossible edges. Both $M,X$ survive by optimality and ordinariness, respectively. Distinct matchings at fixed coverage lift distinctly by their intercell edges. Thus $W$ is preserved and the cheap spectrum can only shrink. Disjoint improvements lift with the completions of exterior edges fixed, so counts cannot increase. Since crossings are unchanged, use the original counts on expanded shores to root quotient trees. Reindex the difference cycles in the quotient and retain the bound $p$.

\paragraph{Removing groups.}
When removing a group of available positions, guess and fix the edges of $X$ joining it to the remaining positions. Together with earlier guesses this determines the holes in both parts. Solve single positions directly. For a binary test try removing either side and recursing on it. At least one has count below $p$.

For a group with a two-coloring of the cells, guess the boundedly many same-color intercell edges of $X$ within the group. Intersect each cell with the group and delete fixed endpoints. Saturation permits at most one further crossing per cell. Subsets of ordinary cells are ordinary. Solve even cells ordinarily and charge completions between opposite-colored odd cells as in contraction, using \cref{sec:bip} on the bipartite graph.

Use $M$ on the remainder except for a possible trim on a specified subset $U_*$ of whole positions.

\section{Finding removable groups with dual prices}\label{sec:prices}

A \emph{probe} gives a feasible laminar dual for costs $c_e-d_e$ with $d_e=0$ on $M$, possibly with added edges. Require the gaps of $M,X$ above its value and $\sum_{e\in X}|d_e|$ to be $O(W)$. Superscript $0$ denotes the optimal base dual. For $B\subseteq V$ let $\mu_B,\chi_B$ count crossings of $M,X$. Call unsaturated priced shores \emph{active}. Since $\mu_B+\chi_B\ge4$ there, summing the two gaps gives
\[
 s(M)+s(X)+\sum_{B\text{ active}}\lambda_B(\mu_B+\chi_B)=O(W).
\]

\paragraph{Cutting the tree.}
Let $A_i$ be the least common ancestor of the ends of $m_i$. For any vertex set $B$, the test $I_i(B)=\1[m_i\subseteq B]$ changes at most $\mu_B+\chi_B$ times, since passing to whole positions alters one endpoint per crossing of $M$. On a tree edge this tests whether $A_i$ lies below it. With lengths $w_B$ the distance between $A_i,A_j$ is $D_w(i,j)=\sum_B w_B|I_i(B)-I_j(B)|$. Write $\operatorname{dist}$ for distance at full prices and $\widehat\Delta=D_\lambda$.

For $0\le w_B\le\lambda_B$ flag edges crossing levels $t+j\delta$, $j\ge0$, in weighted depth, at spacing $\delta=\Theta(W)$. Try one $t$ per gap between depths modulo $\delta$ with $0,\delta$ as boundaries. Some trial has bounded sum of $\mu_B+\chi_B$ over flagged active edges since a uniform offset flags $B$ with probability at most $w_B/\delta$. Positions agreeing on all flagged tests $I_i(B)$ have distance at most $2\delta$ since the path joining their ancestors crosses no level.

To select cells use $w=\lambda$. Guess the active flags and the first saturated edge on each path from the root to one of them. Declare the preceding prefix active, the entire path if none. Select the outermost among these first saturated shores and the unguessed flags. An edge is \emph{remaining} if neither declared active nor at or below a selection. On each root path the remaining edges form a segment crossing no level, of total price at most $\delta$.

\paragraph{The first contraction.}
Clear denominators before normalization and try powers of two from one to twice the sum of absolute costs, so some $W_0$ satisfies $W/2<W_0\le W$. Fix $r,C_*$ from \cref{lem:strip} and $H_0\ge2C_*$, so $C_*L\le\eta W$ for $L=\eps W_0$. Select base cells at spacing $\omega=L/H_1$ for a sufficiently large fixed integer $H_1$. Contract as in \cref{sec:intervals}. Replace the internal prices of each cell $A$ by vertex price $\sum_{v\in A}\pi^0_v+\sum_{B\subseteq A}\lambda_B^0$. The dual value is unchanged. Summing inequalities on a crossing and its completions gives feasibility since every internal odd shore sees at least one crossing. Retained shores keep their crossing counts. Surviving saturated prices total at most $\omega$ through any vertex.

In the quotient let $\Delta^0=D_w$ for the declared base edges at full price and all other edges at zero length. Thus
$\widehat\Delta^0\le\Delta^0+2\omega$ and $\sum_i\Delta^0(i,i+1)=O(W)$ by the active bound. To make $\Delta^0\le\theta$ on survivors, flag at spacing $\theta/2$ in these lengths and remove a side of smaller count at each flag. Only declared edges can be flagged.

\paragraph{Scores.}
Write $\sigma(s_i)=1$, $\sigma(t_i)=-1$. On a saturated shore visiting the difference let $\rho_B$ be $\sigma$ at its port. For $v\in m_i$ put
\[
 q_v=\pi_v+\tfrac12 s_{m_i}+\operatorname{dist}(v,A_i),\qquad
 \tq_v=q_v+\sigma(v)\sum_{B\text{ saturated}}\rho_B\lambda_B I_i(B).
\]
Use $\tq$ only on the difference, omitting shores missing it. Both prices are opposite on mates by the edge equations on $M$. Subtract the computable $q^0$ at endpoints in the quotient, making $q^0=0$ and $|\tq^0_v|\le\omega$.

For any matching, pair its holes arbitrarily and add $q_u+q_v+\widehat\Delta(i,j)$ to its cost per pair $u\in m_i,v\in m_j$. This gives at least the dual value. By parity, the walks from $u$ to $v$ via $A_i,A_j$ pay for every priced cut the matching misses.

On a saturated visit the coefficient of $\lambda_B$ in $\tq_v$ is $\rho_B\sigma(v)\1[v\in B]$, since the climb to $A_i$ pays at the port. These signs cancel on internal $X$ edges and give one at the crossing, since the visit ends on the layer where it starts. On active shores count each crossing of $X$ and each inside endpoint of a crossing of $M$ at most once. Thus for $g_i=c_{x_i}-\tq_{s_i}+\tq_{s_{i+1}}$ the probe bounds give $\sum_i|g_i|=O(W)$, including the slacks on $M,X$ and cost changes on $X$.
The \emph{score} $h_i=\tq_{s_i}-\tq^0_{s_i}$ has variation $O(W)$ around the cycles since $h_{i+1}-h_i=g_i-g_i^0$.

\paragraph{Reading a score.}
For $\theta=\Theta(W)$ we want to remove intervals with $|h_i|\ge\theta$ throughout. Form probe cells at spacing $\delta=\theta/100\ge\omega$. Call positions crossing between cells \emph{visible}. On visible difference positions
\[
 h_i=q_{s_i}+\sum_{B\text{ remaining, saturated}}\rho_B l_B I_i(B),
 \qquad l_B=\lambda_B\text{ for the probe},\quad l_B=-\lambda_B^0\text{ for the base}.
\]
Count both occurrences of a common shore. Selected probe subtrees contribute nothing since each lies in a cell.

For each remaining $B$ with a unique reference crossing, let $v\in m_j$ be the port of the cell containing the port of $B$. Put $\zeta_B=(1-2I_j(B))\sg q_v$, using $\zeta_B=0$ for multiple crossings. A visible position qualifies if
$|q_{s_i}|+\sum_{B\text{ remaining}}l_B\zeta_B I_i(B)$
exceeds a threshold in $[\theta/3,\theta/2]$. Try one threshold per gap between values including the range boundaries. This statistic is independent of the endpoint and lies within $2\delta$ of $|q_{s_i}|$ and $4\delta$ of $|h_i|$ on the difference by the depth bounds.

Suppose a saturated $B$ has nonconstant indicator on the visible positions of a cycle. Its whole visible positions form a run starting at or next to $m_j$, and $\rho_B=(1-2I_j(B))\sigma(v)$. Indeed read the visit from its port. If the reference crossing is visible the ports coincide. Otherwise leaving the cell through its matching edge takes $m_j$ first and gives opposite port signs. Leaving through the $X$ edge gives equal signs and takes the next visible position. Reaching $m_j$ later would include the whole visible cycle.

Partition the visible subsequence of each cycle into boundedly many pieces of score variation at most $\theta/16$. On a piece where a position could qualify, scores have constant sign agreeing with $\sg q_{s_i}$. For a varying saturated term with $m_j$ in the piece, $\zeta_B=\rho_B\sg h_i$ gives exactly the correction to $|h_i|$. If $m_j$ is outside, the run meets a piece end. Such terms have total absolute price $O(\delta)$ per piece and change at most twice each. Together with the score and active variation bounds this gives $O(W)$ statistic variation on the relevant pieces. Adjacent positions disagree for a threshold range at most their statistic difference, so some threshold gives boundedly many changes.

Copy each visible decision to the positions inside its two cells and remove the qualifying group. The copies are consecutive on the difference cycle. Color cells by the sign of $q$ at their ports, giving zero mates opposite colors. Within each relevant piece consecutive qualifying visible positions give opposite colors across the intervening intercell $X$ edge. Thus same-color crossings are bounded, and common crossings always see opposite colors.

Between successive visible positions lie the positions inside at most two cells. Thus the invisible ends of an interval, or the entire interval if it has no visible position, can be removed by at most four tests $I_i(B)$ on ordinary cells. This never removes a visible position. Together these choices suffice since every visible position with $|h_i|\ge\theta$ qualifies.

\subsection{Forcing inexpensive linkages}\label{sec:forcing}

Put $\tau=L/(32r)$ and take $\omega\le\tau/100$. First make $\Delta^0\le\tau$ on survivors. Thus $\widehat\Delta^0\le2\tau$ between any two survivors. For~\eqref{eq:d} and the comparison only, reroot the base tree at $A_j$ for the first surviving position $m_j$, if any. Since $q^0=0$ in the old orientation, for every surviving $v\in m_i$,
\[
 |a_v|=|\operatorname{dist}^0(v,A_j)-\operatorname{dist}^0(v,A_i)|
 \le\widehat\Delta^0(i,j)\le2\tau.
\]

Probe the full quotient for every two disjoint lists of $n$ surviving vertices each, with $n\ge r$ large and fixed. In the even factor problem of \cref{sec:pre} add $r$ source--sink pairs with a free arc in each pair and arcs costing $-10\tau$ from every source to the first list and from the second list to every sink. Using $r-j$ free arcs leaves a size-$j$ linkage after doubling cheaper cycle halves. Pairing the holes within each matching half costs at most $2j\tau$ in total since $q^0=0$. Thus the linkage costs at least $-2j\tau$ and the optimum lies in $[-22r\tau,0]$, with zero attainable by doubling $M$ and taking all free arcs.

Write the outgoing and incoming prices at original vertices as $b_v+\phi_v,b_v-\phi_v$ with height $\phi_v$. Averaging opposite inequalities gives a feasible matching dual with $\pi_v=b_v-\sum_{B\ni v}\lambda_B$ before reorientation and $s_{uv}\ge|\phi_u-\phi_v|$. The optimum is twice this dual value plus the endpoint price sums on free arcs. All summands are nonpositive, so both matching gaps are $O(W)$.

Call a difference interval \emph{easy} if it is a singleton, has $|h_i|\ge\tau$ throughout for a probe, or lies on a side of count below $p$ of a binary test with at most $n$ changes. Use $I_i(B)$ for base and probe shores and for $B=\{v:\phi_v>t\}$, trying one $t$ per gap between distinct heights of each probe. Each easy interval can be removed with boundedly many changes, possibly removing extra positions.

Open each intact cycle by removing one position. Partition the surviving runs greedily into strips with internal sum at most $\tau$ of $\alpha(x_i)=|g_i^0|+\Delta^0(i,i+1)$. There are boundedly many strips since $\alpha(X\setminus M)=O(W)$. On each strip repeatedly take the shortest prefix that is not easy as a unit. Remove the final easy tail and shorten the strip accordingly. Ignore extra removals when defining units. Each unit can be removed in two steps, its easy prefix and its last position.

\begin{lemma}\label{lem:rank}
On these strips for sufficiently large $n$, opposite potentials of magnitude at most $2\tau$ make the strip edges free and give the linkage condition of \cref{lem:strip}.
\end{lemma}
\begin{proof}
Take two lists as in \cref{lem:strip}, with one representative per chosen unit. Suppose an optimal even factor for their probe uses a free arc. Its price sum vanishes by complementary slackness~\cite{tak}. Adding the inequalities for arcs from its source to $u$ on the first list and from $v$ on the second to its sink gives $b_u-\phi_u+b_v+\phi_v\le -20\tau$.

All but $O(W/\tau)$ representatives, independently of $n$, have $b_u\ge-4\tau$. Indeed each unit has some $|h_i|<\tau$, and all but $O(W/\tau)$ units have variation at most $\tau$, giving $|\tq_u|\le2\tau+\omega$. The complemented saturated probe shores form a chain. Exclude the largest new side if any. It meets at most two represented units since a whole unit inside would be easy by its shore test. Elsewhere $\tq_u\le b_u+\tfrac12 s_{m_i}+\sum_{B}\lambda_B$ for $u\in m_i$, summing over complemented active shores splitting $m_i$, since $b_u-\pi_u$ covers all uncomplemented contributions. These errors total $O(W)$, hence are at most $\tau$ off boundedly many representatives.

The remaining heights on the first list exceed those on the second by at least $12\tau$. Some threshold in this gap gives $\mu_B+\chi_B=O(W/\tau)$ since the total height variation along $M,X$ is at most $s(M)+s(X)$. Every unit split by $B$ contains a crossing. For sufficiently large $n$, the test $I_i(B)$ changes at most $n$ times and has a whole unit on each side. One would be easy, a contradiction.

Thus the optimum gives a size-$r$ linkage of cost at most $20r\tau$. Start potentials at $\tq^0$ on each strip and propagate to make internal $x_i$ free. Their magnitudes are at most $\omega+\tau$ by summing $g_i^0$. Only terminals affect linkage costs since mate potentials cancel. The new cost is at most $24r\tau<L$.
\end{proof}

\subsection{Selecting the positions to remove}\label{sec:selection}
If no units remain, finish with $M$. Otherwise \cref{lem:rank} and the hole prices let us apply \cref{lem:strip}. Guess $\Omega$ from its list. Remove by easy pieces the units meeting its complement and $R_b$ units at each end of every remaining run (the whole run if shorter). Call the interiors left by these intended removals \emph{cores}, ignoring extra removals when defining them. Take as $U_*$ all still available positions in $\Omega$. Thus $U_*$ meets the difference in boundedly many intervals inside the cores. All other unassigned positions use $M$.

\section{Comparing sums after trimming}

\begin{lemma}\label{lem:descent}
Starting with $U_*$ in \cref{sec:selection}, boundedly many further removals give the following property unless some recorded cut lowers $p$ on both sides. At the true holes on the remaining $U_*$, every matching within $L$ of the ordinary minimum and cheaper than the true restriction has sum in $z+\mathcal S$ on restoring the true exterior.
\end{lemma}
\begin{proof}
Let $U_*$ meet the difference cycles in $l$ maximal intervals $[i,j]$, with holes $D$ consisting of their $t_i,s_j$. Let $Y$ be an ordinary minimum at these holes, extended by $M$ outside $U_*$.

Between successive intervals of a core, fill gaps containing fewer than $2R_b$ whole units with their true edges $G'$ including both boundary edges, deleting incident reference edges. This joins intervals into blocks. Charge the holes in pairs at the two ends of each block, giving
\[
 Q=c(Y)+c(G')+\sum_{[i,j]\text{ block}}\widehat\Delta^0(i,j).
\]

\paragraph{Stopping.}
Suppose $Q\le L$ and take a replacement as in the statement. Its sum with the true exterior is some $g\in F'$. Extend the true restriction and the replacement by $M$ and fill the same gaps in both. This preserves the difference $g-z$. The filled true restriction differs from $M$ on one path per block, since we opened every difference cycle.

The filled replacement has charge at most $Q+L\le2L$. Reverting all its alternating cycles relative to $M$ leaves the paired holes unchanged and the charge nonnegative by \cref{sec:prices}. Thus the cycles together cost at most $2L$. Reverting one path instead removes two holes. By the triangle inequality, pairing their former partners if necessary increases the charge for pairs by at most the distance between the removed holes, hence at most $2\tau$. Thus each path costs at most $3L$.

Both filled matchings agree with $M$ outside $\Omega$. Move each $t$ hole left to a marked $t$ and each $s$ hole right to a marked $s$ by extending both matchings identically along true edges. The margins and unfilled gaps supply disjoint windows of $R_b$ whole units where both matchings use $M$. Hence we only extend paths, leaving the cycles unchanged. Each extension costs at most $4\tau$ by the free strip potentials. By~\eqref{eq:d} and the hole prices, the extended paths have $d$-value at most $3L+8\tau+2L$ for the replacement and $8\tau$ on the true side. The difference is still $g-z$, so condition~2 of \cref{lem:strip} gives $g-z\in\mathcal S$.

\paragraph{Refinement.}
Suppose $Q>L$, so $l>0$. Pair the holes $D$ arbitrarily by artificial edges $F_*$ costing $-lL$ each and penalize original edges crossing $U_*$ by $lL$. In any perfect matching the original edges cost at least $-2l\tau$ before penalties, by pairing the holes left on strips. The true interior with $M$ elsewhere costs at most $4l\tau$. Thus every optimum uses all artificial edges and avoids the boundary, so $Y+F_*$ is optimal. Both matching gaps and the modification on $X$ are $O_l(W)$ since $X$ crosses $2l$ times.

Compute an optimal laminar dual for this probe, using primes. Remove its qualifying group at $\theta=L/(32l)$ and split off a side of smaller count at each active flag of this trial. Make $\Delta^0\le\theta$ on survivors. Remove a buffer on each side of each filled gap. Use easy pieces to remove $2R_b$ whole units and any intervening partial unit, stopping at core boundaries.

Clip the invisible ends of each surviving run by the cell tests of \cref{sec:prices}, removing runs without visible positions. Remove a sole survivor of an old interval individually. In each still occupied interval call the span $[a,b]$ of its survivors the middle. Its ends are visible and failed the threshold, so $|q'_v|\le\theta$ there. They agree on every probe flag since saturated flags lie in cells. Hence $\widehat\Delta'(a,b),\widehat\Delta^0(a,b)\le2\theta$.

Let $T$ be the true edges of the old blocks except those internal to middles. Use $T\setminus G'$ on the trimmed ends and discarded intervals, exposing both vertices of singleton ends. Add $F_*$ and use $M$ elsewhere. Only $s_a,t_b$ of each middle remain exposed. Pair them at probe charge at most $4\theta$ per middle. Here we need probe optimality. Its dual value equals the cost of $Y+F_*$, so cancelling $F_*$ gives $c(Y)+c(G')\le c(T)+4l\theta$.

Bound each block distance by summing distances across its middles and the runs of $T$ between and around them. For each such run $R$ from $s_i$ to $t_j$, telescoping $g^0$ gives
$c(R)+\widehat\Delta^0(i,j)\le\alpha(R)+4\omega$
since $|\tq^0|\le\omega$ and $\widehat\Delta^0\le\Delta^0+2\omega$. There are at most $2l$ runs. Thus
\[
 L<Q\le\alpha(T)+8l\omega+6l\theta\le\alpha(T)+L/4.
\]
Each new block lies in an old middle. A new filled gap crossing an old gap would contain an unfilled gap or a full buffer, since a truncated buffer leaves no survivor on that side. Thus $\alpha$ on blocks drops by at least $\alpha(T)>3L/4$ from an initial $O(W)$.

This bounds the rounds independently of $H_1$. The next interval count is bounded in terms of previous bounds provided $\omega\le\theta/100$. Only the first contraction needs a flag bound depending on $H_1$, and it starts a fresh count in the quotient. Hence we can choose $H_1$ large enough for $\tau$ and all successive tolerances.
\end{proof}

\section{The algorithm and its running time}\label{sec:algorithm}

Fix $H_0$ and take $n$, then $H_1$, sufficiently large for all $k^2$ levels. Use a sufficiently large fixed integer $P$ to cap guess lengths, numbers of removals, crossing lists and refinement rounds. Use fixed orders. Discard inconsistent trials, including missing ports or failure to project $M$, retaining cuts already recorded.

\begin{figure}[!htb]
\small
\hrule
\medskip
\noindent\textbf{Candidates$(G,c,\gamma,i)$ at depth $i$}
\begin{enumerate}
\item Clear denominators and compute an ordinary optimum $M$ and dual. Return $\varnothing$ if infeasible and $\{M\}$ at depth $k^2$. Otherwise retain $M$ and normalize costs and labels, shifting the dual accordingly.
\item For each scale and contraction in \cref{sec:prices}, make $\Delta^0\le\tau$ and probe the survivors as in \cref{sec:forcing}. Try lists of binary sides, qualifying groups and single positions. Fix crossings at every removal as in \cref{sec:intervals}. Complete by $M$ or try each $\Omega$ in \cref{sec:selection}, taking its available positions as $U_*$ and using $M$ on all other available positions.
\item Try stopping at every round through $P$. To continue, use the $2l>0$ holes left on $U_*$ by fixed crossings to compute an optimal dual of the probe in \cref{lem:descent}. Shrink $U_*$ by trying lists of removals using its qualifying group, flag and cell tests, base tests and the choices of Step~2.
\item At each stop or completion solve the groups as in \cref{sec:intervals}. Also try splitting the original graph of this call at each recorded cut. Recurse at depth $i+1$ on split parts and on trims at their holes.
\item Combine and lift, rejecting inconsistent crossings, missing completions and wrong coverage. Return the pruned union in the original costs and labels.
\end{enumerate}
\medskip
\hrule
\caption{Recursive list search, starting at depth zero.}
\label{fig:algorithm}
\end{figure}

\begin{proof}[Proof of \cref{thm:main}]
For $k=0$ or $E=\varnothing$, ordinary optimization gives the required list. Otherwise perturb once at the root as in \cref{sec:pre}. The algorithm in \cref{fig:algorithm} includes ordinary witnesses directly. For any other witness, guessing its crossings supplies the true holes throughout. With these edges fixed, the parts are independent. By \cref{sec:problem} the restrictions are list entries, and \cref{sec:intervals} gives the required ordinary completions and a decrease of $p$ in successful splits.

In a trim the excess $W_*$ of the true restriction over the local minimum satisfies $0\le W_*\le W$ by substitution. If $W_*=0$ the child witness is ordinary. Otherwise each cheap sum in the child occurs within $(\eps/2)W_*\le L$ of that minimum in parent costs, strictly improving the restriction. Restoring the true exterior translates these sums injectively into $(z+\mathcal S)\setminus\{z\}$ by \cref{lem:descent}, since $z\notin F'$ and contraction can only shrink the cheap spectrum. Since $0\in\mathcal S$, the child has at most $u-1$ cheap sums. Disjoint improvements lift, so $p$ cannot increase.

Hence $(p,u)$ decreases lexicographically between nonordinary witnesses. There are only $k^2$ positive pairs. Pruning preserves the required entries, so the scan in \cref{sec:intro} returns an optimum or certifies infeasibility.

For each $k$ the caps are fixed constants. Cut discovery uses no recursive answers. Trials never test $Q$ or the hidden cycles, counts or marks. After denominator clearing the number of scales is polynomial in the cost bit length. Even failed trials use polynomially many probes, roots per probe, offsets and thresholds. Combine only bounded lists, choosing roots and thresholds only for the selected probes. Thus branching is polynomial and depth is at most $k^2$.

Ordinary optimization, duals and linkage tests take polynomial time by \cref{sec:pre,sec:fixed}. One completion per incident endpoint preserves strict order at fixed coverage under lifting, including in the bipartite routine. Clearing denominators, perturbing, summing prices and costs, scaling by fixed constants and taking remainders and midpoints use polynomial bit length through bounded refinement and recursion. Recompute costs and labels on lifting. Use doubling, addition and negation for multiplication by integers of polynomial bit length.
\end{proof}

\section{Bipartite subproblems}\label{sec:bip}
List the ordinary optimum $M$ first, stopping if infeasible. Normalize its labels to zero and subtract its costs at left endpoints. Orient the other edges from left to right and contract $M$. A perfect matching either keeps the reference edge at a position or uses one incoming and one outgoing arc there. Thus perfect matchings correspond to packings of vertex-disjoint directed cycles, allowing loops. Cycle costs are positive by uniqueness. Clear denominators and use shortest-path potentials from a free source to make arc costs nonnegative without changing packing costs.

Let $A$ be the sums listed so far, initially $\{0\}$. Try powers of two $L$ from one through the total arc cost, using lengths $c_e/L$ and distances $d$. For the next witness $X$ some trial gives $1\le\omega=c(X)/L<2$. Every shorter packing has sum in $A$.

Apply Lemma~9.5 of Bodine and Kerger~\cite{bk} with $m=k+1$, $\Theta=2$ and the sets of positions admitting improvements. By \cref{sec:problem} no $m$ such sets are disjoint and $X$ uses at most $k$ cycles. Without knowing $X$, enumerate polynomially many lists of boundedly many pairs $(u,v)$ with balls $d(u,\cdot)\le s$ and $d(\cdot,v)\le t$, where $s,t\in[\delta,2\delta]$, $\delta=1/16$. Assign each covered position to its first covering intersection. For one list all but boundedly many arcs of $X$ have length at most $\delta$ and stay in one such cell by parts (ii) and (iii), since each ball cuts boundedly many arcs of $X$.

Guess the $h$ exceptions and delete their endpoints in the bipartite graph. Keep available reference edges and only arcs of length at most $\delta$ inside cells. If $d(v,u)>5\delta$, part (i) excludes improvements in the intersection, so ordinary optimization recovers the restriction of $X$ there.

Solve the other cells together. As in Claim~9.D of~\cite{bk}, take shortest paths $P_x$ from $u$ to each $x$ and $R_x$ back in the full graph. Their lengths are at most $2\delta$ and $7\delta$, the latter by the route through $v$. Add $\gamma(P_x)-\gamma(P_y)$ to the label of each arc $xy$, translating all sums equally at fixed holes. A path or cycle $T$ from $x$ to $y$ of length at most $\delta$ inside the cell has shifted sum
\[
 \gamma(P_x T R_y)-\gamma(P_y R_y)\in C=3A-3A,
\]
where $jA$ permits repetitions. Each closed walk has length at most $10\delta<1$ and uses each vertex as tail at most three times. Pad with zero loops and split its regular bipartite graph of tails and heads into three perfect matchings. Dropping padding gives three packings.

A completion of length at most $\omega$ uses cycles and at most $h$ paths, since each start has a fixed incoming arc. Traverse cycles first, then paths, one component at a time. In any prefix set aside the last cycle encountered, even if complete. Earlier cycles have total length below $\omega$ by positivity, so contribute a sum in $A$, including zero for the empty sum. Split the remaining at most $h+1$ paths or cycle portions greedily at length $\delta$. Adjacent pieces of one component together exceed $\delta$, giving fewer than $64$ breaks since $2\omega/\delta<64$. Thus $B=A+(h+65)C$ contains all shifted labels and prefix sums.

We need an injection $f:B\to Q$ into a finite abelian group preserving zero and all additions within $B$. Form the abelian group $U$ with generators $e_b$ for $b\in B$ and relations $e_0=0$ and $e_a+e_b=e_c$ whenever $a+b=c$ in $B$. The map $U\to\Ga$ sending $e_b$ to $b$ distinguishes the generators. Write $U\cong\Z^r\oplus T$ with $T$ finite. Reducing the free coordinates modulo a sufficiently large integer keeps the generators distinct and gives the desired $Q$. Only boundedly many partial addition tables on $B$ occur for fixed $k$, so the least possible order of $Q$ is bounded in terms of $k$.

Enumerate finite abelian group tables in increasing order of size and test injections until one works. Discard trials with retained shifted labels outside $B$. Encode the labels by $f$ and find a cheapest completion for each attainable sum in $Q$ by Corollary~9.6 of~\cite{bk}. For a prefix of shifted sum $p$ and next shifted label $b$, all three elements $p,b,p+b$ lie in $B$ when the completion has length at most $\omega$. As $f(p)+f(b)=f(p+b)$, induction shows that the encoded sum is $f$ of the shifted sum. At the target of the true restriction any cheaper completion would therefore have the same original sum, contradicting optimality.

Restore fixed edges and check coverage and unshifted sums. Append the cheapest candidate outside $A$ across all trials. Stop at $k+1$ entries or on failure and undo normalization. Group orders and exception counts depend only on $k$. Costs and distances have polynomial bit length.

\section{Linkages on alternating paths}\label{sec:linkages}
To prove \cref{lem:strip} we first turn the linkage condition into bounds for smaller sets of terminals.

\subsection{Inverse matrices and linkages}\label{sec:matrices}

For the proof, restrict $\Ga$ to the subgroup generated by the current labels, $z$ and $F'$. For a finite-image character (homomorphism) $\chi:\Ga\to\C^\times$, use variables $z_e t^{c_e}\chi(\gamma_e)$ in the Tutte matrix $K_\chi$ and put $R_\chi=-K_\chi^{-1}$. Write $R=R_1$ for the trivial character.

Over $\C(z_e:e\in E)$ use fractions of finite sums of real powers of $t$, valued by least exponent, extended by subtraction with $\nu(0)=+\infty$. For matrices, write $U[I]$ for restriction to rows $I$, $\nu$ for minimum entry valuation and $\nu_j$ for minimum order-$j$ minor valuation (empty minimum $+\infty$). Differentiation in $z_e$ cannot lower valuation. Distinct matching monomials and optimality of $M$ give full Pfaffians valuation zero, hence $\nu R_\chi\ge-2$ on vertices with $|a_v|\le1$ by~\eqref{eq:d}.

By Jacobi's identity $\nu\det R[I,J]$ is the minimum linkage cost between equal-sized vertex sets $I,J$. In the complementary determinant odd cycles cancel by reversal. Break cost ties lexicographically by edge exponents. Doubling the better half then improves any even cycle other than a doubled edge, including a two-cycle on distinct parallel edges. The cheapest surviving monomial has a unique realization since path directions are forced. At zero costs, nonvanishing means existence.

\paragraph{Uniform bounds.}\label{sec:residue}
Fix a nonprincipal ultrafilter on the positive integers. Identify sequences agreeing on a set in the ultrafilter and read all bounds and limits along it. In the ultraproduct of the valued fields, reduce elements of valuation bounded below modulo those of valuation tending to infinity. This gives a field, since each nonzero class has bounded absolute valuation. Differentiation in any sequence of edge variables descends. In particular on a free edge $xy$ oriented forward,
$\partial_{xy}R_{ij}=R_{ix}R_{yj}-R_{iy}R_{xj}$
when the entries admit reduction.

For varying lists, test rows on all sequences of columns. Vanishing means the minimum valuation tends to infinity, by choosing a minimizing column. The same convention applies to fixed-order minors. Along an arbitrarily long path, adjacent equalities in this field imply equality throughout. The minimum valuation of adjacent differences tends to infinity and bounds the valuation of their sum from below. Proportionality of nonzero vectors propagates likewise. Normalize by one common generic linear functional in each instance, attaining the minimum valuation on each of its finitely many vectors. The normalized vectors then agree at adjacent vertices by the vanishing wedges $x\wedge y=x\T y-y\T x$. Apply this also to maximal-minor vectors to propagate equality of fixed-dimensional row spaces.

\subsection{Sampling triples}\label{sec:triple}

We measure length in units. The required length may depend on $n$, but the linkage cost bound will be independent of $n$.

\begin{lemma}\label{o:lem:sample}
Let $l\ge1$, $r=100(l+1)$, $n\ge r$ and $L>0$. Take disjoint strips including a reference strip. Suppose $M$ is optimal, all edges of $M$ and the strips are free, $\nu R\ge-L$ on the strips and $\nu_r(R[A,B])\le L$ whenever $A,B$ each have $n$ vertices from $2n$ distinct units.

With sufficient length on the reference strip and each of at most $l$ other strips, we can select a triple on each of the latter so that any two disjoint equal-sized sublists of their vertices link at cost at most $c_l L$. The same conclusion holds for a list of fewer than $r-1$ vertices grouped as singles and consecutive pairs, each group in its own disjoint substrip off the reference strip with sufficiently many whole units on both sides. The lengths may depend on $l,n$ and $c_l$ only on $l$.
\end{lemma}
\begin{proof}
For fixed $l$ take $C=10(n+1)^2$. Length $10rC$ and buffers of $2C$ units suffice for some integer $c_l$. Otherwise scale to $L=1$ and take counterexamples with cost bound tending to infinity, allowing $n$ to vary. For the second assertion fix a failing list in each instance. In the residue field of \cref{sec:matrices}, every stated rectangle has rank at least $r$ by taking a witnessing minor. We need only make the boundedly many required cross determinants nonzero.

For a combination $p$ of strip rows of $R$ vanishing on columns $Y$, let $Q_x$ be $R[x,Y]$ modulo the span of the rows used on $Y$ (clear pivot coordinates). Differentiating on a strip edge $xy$ gives
\begin{equation}\label{o:eq:projection}
 p_x Q_y=p_y Q_x,
\end{equation}
since coefficient derivatives contribute only in that span. On any interval with $Q_x\ne0$ throughout, either $p$ vanishes or all $Q_x$ span a line. Indeed $p_x$ divided by the common generic functional on $Q_x$ is constant by telescoping.

Suppose at most $r-2$ rows are used and $Y$ meets at least $2n$ units. In each instance discard the $n-1$ units with largest $\max_x\nu Q_x$ over their vertices. A remaining zero would give $n$ zero rows opposite $n$ unused units of $Y$, contradicting the rank bound. On each remaining run of at least $n$ units the $Q_x$ have rank at least two by the same bound. Thus on the reference strip $p$ vanishes outside fewer than $C$ units, counting discarded units and short runs.

\paragraph{Separated groups.}
The singles and pairs in the statement have independent rows on any $2n$ columns from distinct reference units. Indeed for a relation, each buffer of $2C$ units contains an edge with independent $Q_x,Q_y$ by propagation of proportionality on a long run. Thus $p$ vanishes at its ends. Link each pair outward to the left $t$ and right $s$ so obtained, each single $t$ to the right $s$ and each single $s$ to the left $t$. These free paths cover whole positions with doubled $M$ elsewhere. Their nonsingular minor contradicts the relation. This also works for groups on the reference strip with the columns outside their substrips.

\paragraph{Choosing triples.}
A list of at most $r-2$ strip vertices is \emph{robust} if its rows stay independent on the reference strip after deleting any $C$ units. By the vanishing bound they are then independent on any $2n$ columns from distinct reference units.

Starting with the empty list, suppose the previous triples give a robust list $I_0$ of $e$ rows. Pair $e+1$ disjoint intervals on the next strip with $e+1$ disjoint reference intervals, all of length $2C$ with disjoint buffers of $2C$ units on both sides. Reserve $2n+(e+1)C$ extra reference units. For some pair $I,Z$, every edge $g$ in $I$ and vertex $z$ in $Z$ give a robust list $(I_0,g,z)$, using both ends of $g$. Otherwise delete the union of exceptional units for one failure per pair. On the surviving columns $I_0$ still has rank $e$, so the new rows add at most $2(e+1)$ dimensions. Yet all $3(e+1)$ new rows are independent on the spare columns by the separated group argument.

If no triple in $I$ extends $I_0$ robustly, each edge $g$ and the next vertex give a dependence with $I_0$ on the columns $Y$ of a failure. Subtract from that vertex's row the combination of $B=(I_0,g)$ agreeing on $Y$, obtaining $p$. The rows used on $Y$ span just $B$ there, so each $Q_z$ on $Z$ is nonzero by robustness of $(B,z)$. Since $Y$ meets $Z$, \eqref{o:eq:projection} propagates $p=0$ throughout $Z$. Thus consecutive lists $B$ span the same $(e+2)$-space there, giving rank at most $e+2<r$ from $I$ to $Z$ by telescoping.

\paragraph{Cross minors.}
For either list a singular cross matrix gives nonzero left and right null combinations $p,q$ on the two disjoint sublists. Differentiating the paired expression on every edge $xy$ of the reference strip gives $p_xq_y=p_yq_x$, since coefficient derivatives multiply zero. Discarding the $2n-1$ units of largest maximum valuation of $p$ leaves it everywhere nonzero by independence on any $2n$ representatives. In $2C$ reference units this leaves a run of $2n$ units where $q/p$ is constant, contradicting the same independence.
\end{proof}

\section{A triple on each layer}\label{sec:layers}

For a target set $A$ put $U=R[:,A]$.

\begin{lemma}\label{y:lem:plain}
At zero costs, for each integer $q\ge0$ there is an $h=h(q)$ such that if the ends of $h$ positions on one strip have jointly independent rows of $U$, then either prescribed layer of that strip contains the centers of $q+1$ triples with jointly independent rows.
\end{lemma}
\begin{proof}
By reversal take triples centered on the $s$ layer. Put $e=3q$, $p=10(e+1)$ and $h=28p$. Suppose a maximal list of such triples with independent rows has at most $q$ members. Modulo the span $C$ of these rows write $x_i$ for the image of $U_i$. Every triple centered at $s$ is dependent modulo $C$.

Take $p$ successive substrips. In each, the middle spans four indicated positions with twelve more in each buffer. Choose one middle edge per substrip. After dropping at most $3(e+1)$ substrips the chosen pairs are jointly independent modulo $C$, with a pair in each remaining buffer independent modulo $C$ and all the chosen rows. Indeed the chosen rows with $C$ span at most $2p+e$ dimensions. Fewer than $2(e+1)$ buffers fail since each failed buffer contributes twelve independent directions to that span, one from each indicated pair. On the surviving substrips the chosen pairs are independent before projection by the separated group argument of \cref{o:lem:sample}, using the buffer pairs in~\eqref{o:eq:projection}. Passing modulo $C$ costs at most $e$ more pairs by retaining a basis.

Choose a dependent middle edge modulo $C$ wherever possible and drop the exceptional substrips. Drop at most $e$ more so the four indicated positions in every remaining middle are jointly independent modulo $C$. Call a change of plane between consecutive middle edges a \emph{break}. It can occur only at a $t$ vertex. In each middle one break separates the first two indicated positions and another separates the last two. Between and including these breaks some consecutive breaks $a,b$ have independent images, since otherwise one line belongs to both the second and third position planes. With $u$ the mate of $a$, their common plane gives $x_b=\alpha x_a+\beta x_u$, $\beta\ne0$. Repeat the selection with the edges $au$. This leaves at least $p-6(e+1)-e>3e$ planes in direct sum, each with its buffer pairs.

Lift each relation $v=(-\alpha,-\beta,1)$ on $(a,u,b)$ to $(v+w)U=0$ by coefficients $w$ on the fixed list, padding with zeros. For $f=(v+w)R$ use~\eqref{o:eq:projection} modulo $C$ and this plane. The outer edges at the breaks give $f_a=f_b=0$. The first and last edges of every other selected interval give zero on its $(a,u,b)$ since the planes are disjoint. All $f$ vanish also at the $s$ vertex $z$ of the selected pair in each right buffer.

Stack the $v,w$ as $V,W$. Then $(V+W)RV\T$ is diagonal with entries $-\beta f_u$. Its sum with its transpose has rank at most $2e$ by skew symmetry and $\rk W\le e$. Hence in characteristic zero at least $e+1$ relations have $f_u=0$. But the minor from all $(a,u,b)$ to the corresponding $(a,u,z)$ is nonsingular by trivial paths at $a,u$ and forward paths from $b$ to $z$. These $e+1$ independent combinations of its rows cannot lie in the span of at most $e$ fixed rows on those columns.
\end{proof}

\subsection{Contraction and expansion}\label{sec:tight}
Measure costs in units of $L>0$ and let $V_L$ be a union of positions with $|a_v|\le1$. Zero slack gives $2\sum_{U\supseteq\{v,w\}}\lambda_U=a_v+a_w$ on $vw\in M$. Thus for any edge $uv$ in $V_L$, $\widehat c_{uv}=s_{uv}-2\sum_{U\supseteq\{u,v\}}\lambda_U\ge-4$, since each such $U$ contains the whole position of $u$ or $v$. In $V_L$, cutting a substrip from a strip deletes at most two nonmatching edges. By additivity and nonnegativity, the substrip's $d$-value exceeds the original by at most $8$.

Retain $r$ matchings, including $M$, and their edges. Let $S$ be their total $d$-value. Protect $p_0$ positions with $|a_v|\le1$, including all positions of holes. A priced set is \emph{tight} if it contains no whole protected position and all $r$ brackets in~\eqref{eq:d} vanish. It holds at most one protected vertex, its port. The other prices total at most $S+p_0$ by~\eqref{eq:d} and the price bound on whole positions.

Contract maximal tight sets, retaining the crossing edges. At each contracted end a crossing has an interior matching missing its endpoint and crossing each tight descendant once together with the edge. The matching supplying the edge supplies this \emph{completion}. For a hole at a protected port use the reference interior.

The retained edges' slacks and price-weighted nontight crossings together total at most $S+r(S+p_0)$ by summing~\eqref{eq:d}. A linkage with both halves retained survives, since together they cross each tight set twice, or once at a terminal. Double one half of any remaining even cycle. A strip with protected end positions and retained shift survives with layers and protected positions in order. Each visit uses one crossing each of $M$ and the shift, hence has odd length in vertices, except at an end hole where the shift has no crossing and the outside mate forces a singleton visit.

\begin{lemma}\label{y:thm:main}
Let $B,D_0\ge1$ and take $h=h(q)$ from \cref{y:lem:plain}. Suppose a strip in $V_L$ has $d$-value at most $B$ and the ends of $h$ of its positions link at cost at most $D_0$ to vertices of $A$ off the strip, with $|a_v|\le1$ on positions meeting $A$. On either prescribed layer there are $q+1$ disjoint triples jointly linked to vertices of $A$ at cost bounded in terms of $B,D_0,q$.
\end{lemma}
\begin{proof}
Retain $M$, the shift and both linkage halves. Protect the indicated positions, strip ends and positions of the $2h$ targets used. Then $p_0\le3h+2$ and $S\le B+D_0+4h$. A contraction at a target misses the strip since its reference crossing lies off it. In the contraction \cref{y:lem:plain} gives a linkage from the desired triples to a subset of these targets.

By reversal take centers on the $s$ layer. Expand each center directly to its original vertices. Its strip visit is $s_0,t_1,\ldots,t_l,s_l$, with neighboring terminals $t_0,t_{l+1}$ still contracted if necessary. On the expansion together with these neighbors, the completion of the incident linkage edge is a matching $N$ missing $t_0,z,t_{l+1}$, where $z$ is the entry vertex. For $0\le i\le l$ let $P_i$ use $M$ inside the center off the visit, $t_js_j$ for $0\le j<i$ and $s_jt_{j+1}$ for $i<j\le l$. Its holes are $t_i,s_i,t_{i+1}$.

For some $i$ the three paths of $N\cup P_i$, trivial at shared holes, join the two hole sets. Otherwise each union pairs two holes of $N$. Passing to $P_{i+1}$ first adds $t_is_i$, joining two holes of $P_i$. This cannot create a new pair of $N$-holes since only one path joins the two sets. Deleting $s_{i+1}t_{i+2}$ cannot create one either. Hence the same pair persists throughout. This is impossible since $t_0$ is shared at $i=0$ and $t_{l+1}$ at $i=l$.

Concatenate these paths with the contracted linkage. The triples stay disjoint since each uses only its original three contracted vertices. At each remaining contraction superpose the two incidence completions. At a terminal replace one incidence by an exposure. Use the reference interior at target ports and the completion of the omitted strip edge at any neighboring terminal. This gives paths and even cycles.

Each retained edge occurs at most twice. Slacks and nontight crossings therefore cost at most $2S+8(S+p_0)$, plus at most $S+p_0+1$ per terminal for nontight brackets and conversion to cost. At a tight set the two brackets sum to crossings plus final terminals inside minus two. This is zero for ordinary completions and exposures. In a center expansion $N$ with its incident edge contributes one crossing at every tight subset. For a subset avoiding $s_i$, $P_i$ contributes just one crossing or terminal since it agrees there with $M$ or the shift up to an exposure. The same holds for a visit consisting just of $s_i$. A longer visit containing $s_i$ has at most two crossings of $P_i$ and three terminals. It contains the whole position of $s_i$ or $t_{i+1}$, so these sets have total price at most $2(q+1)$. Finally double the cheaper half of each even cycle.
\end{proof}

\section{Comparing path gains}\label{sec:packing}

Each path component $P$ of $M\sym Y$ is a strip of gain $\gamma(P\setminus M)$. To compare matchings at the same holes, we express an image of each gain as a product of endpoint factors.

Cutting substrips raises the bound $100$ in \cref{lem:strip} to $108$ by \cref{sec:tight}. For $k\ge1$ put
\[
 d_*=(k+1)^2,\qquad r_*=\max\{2,4(k-1)d_*\},\qquad
 q=d_*r_*,\qquad h=h(q),\qquad m=16h
\]
using \cref{y:lem:plain}. Write $\mathcal S_{\le 2L}$ for the sums of perfect matchings of cost at most $2L$. For a homomorphism $\Phi:\Ga\to(\C^\times)^d$, $d\le d_*$, and factors $\rho_v\in(\C^\times)^d$ at marked vertices, a strip $P$ with marked ends $u,v$ is \emph{incorrect} if it violates
\begin{equation}\label{eq:end}
 \Phi(\gamma(P\setminus M))=\rho_u\rho_v .
\end{equation}

\begin{lemma}\label{lem:comparison}
For each $k\ge1$ there is an integer $\ell\ge m$ and for each $C,D_0\ge1$ a constant $C_*\ge2$ with the following property. In \cref{sec:problem} suppose $0<C_*L\le\eta W$. Use units of $L$ for costs and prices.

Take $\ell$ triples on disjoint pairs of positions with $|a_v|\le1$ at all four vertices of each pair. Let $A_0$ be their centers. Suppose the shift on each such pair has $d$-value at most $C$ and any two disjoint equal-sized lists of triple vertices link with both halves of $d$-value at most $C$. Let $V_L$ consist of positions with $|a_v|\le1$ at both ends, omitting positions meeting $A_0$.

There exist $A\subseteq A_0$ of size $m$, marks in $V_L$ with factors and a homomorphism $\Phi$ satisfying
\begin{equation}\label{eq:separate}
 \Phi(\mathcal S_{\le 2L})\cap\Phi\big((F'-z)\setminus\mathcal S\big)=\varnothing
\end{equation}
in original units. Among strips in $V_L$ of $d$-value at most $108$,
\begin{enumerate}
\item a strip containing $h$ positions whose ends $E$ satisfy $\nu_{2h}(R[E,A])\le D_0$ has a mark on each layer, and
\item every family of disjoint incorrect strips has size at most $q/2$.
\end{enumerate}
\end{lemma}

The proof in \cref{sec:generic,sec:forms,sec:weighted} uses independent variables on the edges. The algorithm needs only ordinary linkage tests to cover the incorrect strips.

\subsection{Covering incorrect strips}\label{sec:cover}

We test both ends of each position together. Put $U=R[:,A]$ and $n_1=8h$. Given $D_1\ge1$, take $R_0=D_1+4n_1$ and $D_0=4h(R_0+3)$. For a set $Q$ of positions in $V_L$ let $f(Q)$ be the minimum linkage cost from all their ends to as many vertices of $A$. Thus $f(\varnothing)=0$, and $f(Q)$ is the minimum full minor valuation of those rows of $U$, with $+\infty$ for infeasibility. For $|Q|<4h$ and $f(Q)<\infty$ put
\[
 Z_Q=Q\cup\{a\text{ a position in }V_L:f(Q\cup\{a\})>f(Q)+R_0\}.
\]
The terminal lists are disjoint since $V_L$ avoids $A$. Enumerate these sets by ordinary linkage tests in polynomial time for fixed $h$.

\begin{lemma}\label{lem:small}
Any set of positions in $V_L$ contained in no $Z_Q$ supplies $4h$ positions every $h$ of which meet the minor bound of \cref{lem:comparison}. No $Z_Q$ contains $n_1$ positions whose $2n_1$ rows have a full minor of valuation at most $D_1$.
\end{lemma}
\begin{proof}
Starting with $Q=\varnothing$, keep adjoining a position of the set outside $Z_Q$. Each step increases $f$ by at most $R_0$. After $4h$ steps, expansion of a cheapest full minor on any $2h$ rows gives valuation at most $4hR_0+12h$ for some minor there, since the remaining entries have valuation at least $-2$.

For the second claim clear minimum-valuation pivot columns of the rows for $Q$ from every row. The subtracted and remaining entries have valuation at least $-2$ by Cramer's rule. For a pair in $Z_Q$ the remaining second minors have valuation above $R_0$ by adjoining the pivot. In a full minor on $n_1$ such pairs expand each row into subtracted and remaining parts. Fewer than $8h$ subtracted rows occur in a nonzero term, leaving a whole remaining pair. Expansion on it gives valuation above $R_0-2(2n_1-2)>D_1$.
\end{proof}

\pagebreak[3]
\begin{lemma}\label{lem:cover}
Under the hypotheses of \cref{lem:comparison} with this $D_0$, one can remove at most $q/2$ sets $Z_Q$ so that every remaining strip of $d$-value at most $100$ with marked ends satisfies~\eqref{eq:end}.
\end{lemma}
\begin{proof}
Within a violation choose an inclusion-minimal incorrect substrip, with no cost restriction. It and all its substrips have $d$-value at most $108$ by cutting from the original strip as in \cref{sec:tight}. If no $Z_Q$ covers it, group the $4h$ positions from \cref{lem:small} into four successive groups of $h$. The span of each group has marks on both layers by \cref{lem:comparison}.

Take a marked $t$ in the second span and a marked $s$ in the third. The prefix ending at $s$, the suffix starting at $t$ and their overlap satisfy~\eqref{eq:end} by minimality. Multiplying the first two formulas and dividing by the third gives the formula for the whole substrip, a contradiction. Remove a covering set and repeat. The chosen substrips are disjoint, so \cref{lem:comparison} bounds the number of sets by $q/2$.
\end{proof}

\begin{proof}[Proof of \cref{lem:strip}]
Measure costs in units of $L$. Take $\ell$ from \cref{lem:comparison} and put $r=100(\ell+1)$. Choose $C=c_\ell+2\ell+1$ and $D_1=c_\ell+n_1$, then $D_0$ as above and round $C_*$ from \cref{lem:comparison} up to an integer. These choices depend only on $k$.

\paragraph{Enumeration.}
Guess $\ell$ centers $A_0$ on distinct positions and an $m$-subset $A$ of $A_0$. Let $V_L$ consist of positions with $|a_v|\le1$ at both ends, omitting those meeting $A_0$. Guess at most $q/2$ sets $Q$ of fewer than $4h$ positions in $V_L$ with finite $f(Q)$. Output $\Omega=V_L\setminus\bigcup_Q Z_Q$ for each guess, and include $\varnothing$. This uses only the given costs and dual, $M$ and $L$. For each linkage test clear denominators. Theorem~4.3 and Section~5 of~\cite{tak} give polynomially many additions, subtractions and comparisons, hence polynomial bit length.

\paragraph{Existence.}
Extend the given potentials by zero off the strips and apply \cref{o:lem:sample} with $\ell$ triples. The minor hypothesis follows from the linkage condition. The entry bound follows from~\eqref{eq:d} since two hole prices and two potentials cost at most one. Put $N=20(n+1)^2$. Reserve $T=(\ell+1)5rN+2\ell N$ initial units of one strip for a reference strip and $\ell$ selection strips of $5rN$ units each, with $N$ private units on both sides of each selection strip. If all strips are shorter, use $\Omega=\varnothing$ and mark nothing. Then $Y=Y'=M$ in condition~2.

Take the resulting centers $A_0$. Restoring costs affects only terminals since mate potentials cancel. Including hole prices costs at most $1/2$ per terminal. Thus $C$ suffices for both halves by nonnegativity and also for the triple shifts. For any $m$ centers $A\subseteq A_0$, choose $j\le n_1$ disjoint blocks of $2N+1$ units outside the reservation, one position per middle unit. Their ends link to any $2j$ centers in $A$ at cost at most $D_1$. Indeed $2j\le2n_1=m$, the $j$ pairs and $2j$ singles form separated groups on $4j<r-1$ vertices, and restoration adds at most $j$.

Use $A$ from \cref{lem:comparison} and remove the cover of \cref{lem:cover}, retaining only marks in $\Omega$. Outside the reservation each $Z_Q$ meets fewer than $n_1(2N+1)$ units per strip. Otherwise skip $N$ units at each end and greedily select $n_1$ occupied units spaced more than $2N$ apart, contradicting \cref{lem:small}. Every $h(2N+1)$ consecutive units there wholly in $\Omega$ contain marks on both layers by the same linkage bound and \cref{lem:comparison}, since each substrip has $d$-value at most one. Thus $R_b=T+(q/2)n_1(2N+1)$ suffices.

For $Y,Y'$ in condition~2 revert all cycles of $M\sym Y'$ simultaneously in $Y'$, obtaining $Y''$. Flipping just these cycles in $M$ gives a perfect matching of cost at most $2L$ in original units, with sum $\sigma=\gamma(Y')-\gamma(Y'')\in\mathcal S_{\le 2L}$. Only the paths remain in $M\sym Y''$. By \cref{lem:cover}, multiplying~\eqref{eq:end} over the paths gives $\Phi(\gamma(Y''))=\Phi(\gamma(Y))$, one factor per common hole. Hence $\Phi(\gamma(Y')-\gamma(Y))=\Phi(\sigma)$, giving condition~2 by~\eqref{eq:separate}.
\end{proof}

\section{Independent blocks of the ordinary inverse}\label{sec:generic}

We first work without costs and labels. Call the position of a triple's center, ordered with the center first, its \emph{observation}. Write $R[i,j]$ for the two-by-two block on observations $i,j$.

\begin{lemma}\label{lem:generic}
For each $n$, sufficiently many triples on pairwise disjoint sets of positions with linkages between any two disjoint equal-sized lists of their vertices admit $n$ observations on which the $4\binom n2$ entries of $R[i,j]$, $i<j$, are algebraically independent over $\C$.
\end{lemma}

We prove independence first in characteristic three. Differentiating a putative relation in the variable of an extra reference edge inserts a two-step path into each block. We will isolate one path at a time and show that its contributions span all two-by-two matrices. This forces every partial derivative of a relation of least degree to vanish.

\subsection{Limiting data and choices}

Take a growing sequence of counterexamples. Use the ordinary inverse $R$ over $\KK=\overline{\F}_3$ and put $P=\pf K$. The reference matching supplies a monomial in $P$, and all cross minors on disjoint triple lists are nonzero by the linkage monomial of coefficient $\pm1$ in \cref{sec:matrices}.

\paragraph{Finite and limiting relations.}
List all polynomial equalities over the countable field $\KK$ in $P$ and the inverse blocks on finite ordered lists of observations. By finite Ramsey retain growing samples on which growing initial segments of these tests depend only on order. Index each sample by an initial segment of an enumeration of $\Q$, respecting the usual order on the segment.

Take a nonprincipal ultraproduct $\mathbb U$ of the algebraic closures of $\KK(z_e:e\in E)$. A first-order field assertion holds there exactly when it holds in almost all instances. This follows by induction, choosing witnesses coordinatewise for existential quantifiers. In particular $\mathbb U$ is algebraically closed. Every increasing bijection of $\Q$ induces an automorphism of the field $\LL$ generated over $\KK$ by the limiting data, fixing $P$ and constants.

For each fixed tuple of data its entire relation ideal over $\KK$ agrees with the limiting ideal in almost all instances. To see this, take $v$ coordinates independent in the limit. Suppose their finite transcendence degree is some $a<v$ in almost all instances. Among the edge variables take a transcendence basis over the selected coordinates and move it into the coefficient field, leaving $a$ variables. The monomials of degree at most $D$ in the coordinates, multiplied by $P^D$, have individual degrees at most $2D$ in these variables, by the multiaffine Pfaffian formulas, including $P=P^2/P$. Choose $D$ with $\binom{v+D}{v}>(2D+1)^a$. This gives a relation over the enlarged coefficient field, hence over $\KK$ since the moved variables are independent over the coordinates. Comparing edge coefficients after clearing denominators gives a nonzero relation over $\F_3$. Since there are only finitely many such polynomials of degree at most $D$, one recurs in almost all instances, a contradiction.

Now finite generation gives containment of the limiting ideal in the finite ideals there, and equality follows since both are prime of the same dimension. The tuple also retains its transcendence degree over the ultraproduct $\KK_*$ of the constant fields, by finite independence applied to each fixed set of monomials.

\paragraph{Choices on pairs.}
For $i\ne j$ write $\LL_{ij}$ for the field generated over $\KK$ by the data after omitting blocks $ij,ji$. Take the first possible basis over $\LL_{ij}$ from $1$, the entries of $R[i,j]$ and their quadratic products including squares, in fixed order starting at $1$ and using $i<j$. Quadratic products arise when we differentiate diagonal blocks. A \emph{choice} on $ij$ is an $\LL_{ij}$-linear functional on this span killing $1$ and assigning arbitrary values in $\KK$ to the other basis elements. For finitely many chosen pairs all expansion coefficients lie in the common field omitting just those pairs. Indeed uniqueness fixes the coefficients under order automorphisms fixing the two indices of the pair being expanded, so we can move all auxiliary indices outside the finite list. Products taking one basis element per chosen pair are independent over this field by separating one pair at a time. Thus choices apply simultaneously to identities of degree at most two per chosen pair, killing terms missing a chosen pair.

Write $Y_{ij}$ for the image of $R[i,j]$ under a choice. Put $J_0=\left(\begin{smallmatrix}0&1\\-1&0\end{smallmatrix}\right)$ and let $H_{ij}$ be the $\LL$-span of the matrices $U_{ij}=Y_{ij}J_0$. Reversal takes adjugates, so $H_{ji}=\adj H_{ij}$.

\begin{lemma}[Local freedom]\label{lem:free}
For every pair $ij$ there is a choice with $Y_{ij}\ne0$. If $j,j'$ are distinct and on the same side of $i$, the columns of the possible $Y_{ij},Y_{ij'}$ together span $\LL^2$.
\end{lemma}

We prove \cref{lem:free} in \cref{sec:productdenom,sec:localfreedom}. Here we use it to prove \cref{lem:generic}.

\subsection{From local freedom to independence}

\begin{proof}[Proof of \cref{lem:generic}]
We first rule out a bounded-rank matrix obtained by projecting each observation onto a line. This will force the images of the choices to span every two-by-two matrix.

\paragraph{A rank bound.}
Fix $d$. For all sufficiently large $b$ and disjoint $b$-sets $I,J$ we have
\begin{equation}\label{eq:rect}
 \rk[(\alpha_i-\beta_j)l_i\T R[i,j]]_{i\in I,j\in J}>d
\end{equation}
for all nonzero two-columns $l_i$ and scalars with $\alpha_i\ne\beta_j$ across the sets, over the algebraic closure.

In each cell $ij$ take a basis starting with $1$ from $1$ and the four entries of $R[i,j]$ over $\LL_{ij}$. The $N$ products taking one basis element per cell are independent over the field omitting the rectangle. All expansion coefficients belong to that field. If the rank were at most $d$, factor the matrix through dimension $d$. The two factors, the $l_i$ and the scalars use $w=(3d+4)b$ parameters. Each cell gives two equations linear in its basis with coefficients of degree at most two in these parameters.

Whenever some choice gives $l_i\T Y_{ij}\ne0$, one equation has a nonzero coefficient on a basis element other than $1$. By local freedom this fails in at most two cells per row, one on either side of $i$. Select one such coefficient in each successful cell. Multiply all $N$ products by the product of the selected coefficients and use the equations to eliminate the corresponding basis elements. Each cell had at most five basis elements. The resulting independent family therefore lies in a space of dimension at most
\[
 N(4/5)^{b^2-2b}\binom{2b^2+w}{w}<N
\]
for large $b$. Indeed the binomial counts parameter monomials of degree at most $2b^2$, even allowing the parameters to depend on the blocks. This proves~\eqref{eq:rect}.

\paragraph{Excluding a compression.}
Suppose that on arbitrarily large finite lists in the limit there are nonzero two-columns $h_i$ over a common extension of $\LL$ of degree at most two with $[h_i\T R[i,j]h_j]$ of rank at most a fixed integer $c$. Fix $b$ for~\eqref{eq:rect} with $d=6c+4$. Transfer this test and the compression on a sufficiently large fixed list to a finite graph, using rational expressions in the data and one common quadratic root if needed. The resulting extension of $\KK(z_e:e\in E)$ has degree at most two, hence is separable in characteristic three. Edge derivatives extend by implicit differentiation.

Write $x_i,y_i,w_i$ for the center, its mate and the third vertex of triple $i$. At most $2c+1$ columns have second coordinate zero, since two disjoint lists of $c+1$ such centers give a nonsingular cross matrix by linkage. Discard them and scale the others to $h_i=(s_i,1)\T$. Pad these columns by zeros outside their observations to form $A$. Using the full matrix $R=-K^{-1}$, put $B=A\T R A$, $N=RA$ and $\rho_{ij}=N[x_i,j]$. For any edge derivative, with $a_i=\dot s_i$, we have
\[
 \dot B=Z(a)-N\T\dot K N,\qquad
 Z(a)_{ij}=a_i\rho_{ij}-a_j\rho_{ji},
\]
by~\eqref{eq:inverse} and $A\T R=-N\T$. Differentiating a rank factorization gives $\rk\dot B\le 2c$, so $\rk Z(a)\le 2c+2$.

Put $t=c+3$ and fix $3t$ triples. For their $6t$ edges $e=x_i y_i,x_i w_i$ we seek a common list $L$ of $3t$ other observations such that the matrices $\partial_e A[:,L]$ span at most one dimension. Keep a large sublist of the remaining indices $j$ on which the subset of these $6t$ edges with $\partial_e s_j\ne0$ is constant. If this set is empty any $3t$ indices suffice. Otherwise choose $e_0$ in it and put $\delta_j=\partial_{e_0}s_j$. For $a_j=\partial_e s_j$ put $r_j=a_j/\delta_j$. Since $Z(a)_{ij}-r_i Z(\delta)_{ij}=(r_i-r_j)\rho_{ji}\delta_j$, the matrix $[(r_i-r_j)\rho_{ji}]$ has rank at most $4c+4$. Also $[(r_i-r_j)B_{ij}]$ has rank at most $2c$. In the column basis $h_j,(1,0)\T$ the row $h_i\T R[i,j]$ is $(B_{ij},-\rho_{ji})$. Hence $2b$ distinct ratios would contradict~\eqref{eq:rect} by splitting their indices into two $b$-sets. Pigeonholing the ratios for all $6t$ edges gives the desired $L$.

Thus for some fixed edge $e_0$ among the $6t$ and scalars $\lambda_e$, the derivations $D_e=\partial_e-\lambda_e\partial_{e_0}$ annihilate $A[:,L]$. Write $g_v=N[v,L]$ and let $C$ be the span of the rows of $B[:,L]$ and the two rows $g_v$ at the ends of $e_0$. For each of the $6t$ edges $e=uv$, the rows $g_u,g_v$ are dependent modulo $C$. Indeed for columns $p,q$ annihilated by $C$, apply $D_e$ to $B[L,L]p=0$ and multiply by $q\T$. Alternation removes the term in $D_e p$, and~\eqref{eq:inverse} gives $(g_u q)(g_v p)=(g_v q)(g_u p)$ since the terms at $e_0$ vanish. Also $s_i g_{x_i}+g_{y_i}\in C$. Thus the three rows of each fixed triple span at most one dimension modulo $C$, even when $g_{x_i}\in C$.

Let $S$ consist of the vertices of any $t$ of the fixed triples and put $Q=N[S,L]$. Adjoining its rows to $C$ gives a space of dimension at most $t+c+2$. The rows $g_v$ on the $3t$ fixed observations have rank $3t$, since the cross matrix of $R$ to the observations in $L$ is nonsingular by linkage and $A[:,L]$ has full column rank. Modulo the enlarged space the center rows alone therefore have rank at least $3t-(t+c+2)\ge t$.

Among the other $2t$ triples take $t$ with $g_{x_i}$ outside this space. For each choose a column $p$ annihilated by the space with $g_{x_i}p=1$. For either edge $e=x_i v$ of this triple, $(D_e Q)p=-Q D_e p$ belongs to the column space of $Q$. Since $p$ annihilates both rows at $e_0$, by~\eqref{eq:inverse} this column equals
$\pm(R[S,x_i]g_v p-R[S,v])$.
Thus modulo the column space of $Q$ both neighbors give multiples of the center column. The cross matrix from $S$ to these $t$ triples has rank at most $t+(t+c+2)<3t$, contradicting linkage.

\paragraph{Multiplying the images.}
We differentiate on $\LL$ inside the ultraproduct of the \emph{rational function fields}. By~\eqref{eq:inverse} differentiation in the reference variable of $k$ sends $R[u,v]$ to $R[u,k]J_0R[k,v]$ and $P$ to $P$ times the upper-right entry of $R[k,k]$, so preserves $\LL$.

For distinct $i,k,j$ we have $H_{ik}H_{kj}\subseteq H_{ij}$. Take defining linear forms $\ell$ of $H_{ij}$ over $\LL_{ij}$, possible since all choice images have entries there. Since all choices kill $\ell(R[i,j]J_0)$, its value lies in $\LL_{ij}$. Differentiate this identity at a fresh $k$ and apply choices on $ik,kj$. A derivative of an omitted-field expression avoiding $k$ inserts $k$ into one block or differentiates $P$. No such term uses both chosen pairs. Thus $\ell(U_{ik}U_{kj})=0$. Order automorphisms give the inclusion for every $k$.

Every $H_{io}$ contains an invertible matrix. Otherwise by homogeneity and reversal every nonzero member of every $H_{ij}$ has rank one. Write such a matrix as $uv\T J_0$. Its column line at $i$ is spanned by $u$, and that of its reverse at $j$ by $v$. Take two paths from $i$ to $o$, each visiting first a distinct index to the right of both endpoints and then a distinct index to their left. At each of the six indices require the two incident lines to be distinct. Each condition is possible by local freedom since both neighbors lie on the same side. They hold simultaneously for some choice of the six matrices, since these are nonempty open conditions on a product of vector spaces over an infinite field. The products along both paths are nonzero since consecutive lines pair nontrivially under $J_0$. Their sum in $H_{io}$ is invertible by independence at both ends.

Fix an anchor $o$. Choose invertible $D_i\in H_{io}$ by moving one formula on an interval avoiding its fixed auxiliary indices. Then $D_i^{-1}\in H_{oi}$ by adjugation. The spaces $D_i^{-1}H_{ij}D_j$ there contain the identity and multiply along triples. Multiplication by identities identifies all these spaces with one unital algebra.

If this algebra is proper in $M_2(\LL)$, it has an invariant line over at most a quadratic extension. Indeed a nonscalar element supplies either both diagonal units in an eigenbasis or an upper off-diagonal unit in a Jordan basis. In either case absence of an invariant line supplies the remaining units by multiplication.

Normalize a vector $w$ on this line to have first nonzero coordinate one, and put $h_i=-J_0D_iw$. Shrink the interval away from the fixed indices defining $w$ or its irreducible quadratic. In the quadratic case order automorphisms fixing those data extend fixing $w$, and pair bases remain independent over $\LL_{ij}(w)$ by irreducibility over $\LL$. Invariance gives $h_i\T Y_{ij}h_j=0$ for every choice, since $U_{ij}D_jw$ lies on the line of $D_iw$. Both $h_i,h_j$ omit the pair, so all nonconstant basis coefficients vanish in
$f_{ij}=h_i\T R[i,j]h_j$, giving $f_{ij}\in\LL_{ij}(w)$.
Fix $i$ and move such an expression on a smaller interval to its right to write $f_{ij}=G(\xi,x_j)$ with $G$ rational, $\xi$ fixed and $x_j$ using only $j$ and auxiliaries other than $i$.

Differentiate in the reference variable of a fresh $k$ in this interval, extending to $w$ by implicit differentiation. For $j\ne k$ the derivatives of $x_j,h_j$ omit $ik$, and those of $\xi,h_i$ have degree at most two in this pair. Applying one choice on $ik$ for all such $j$, with $c_{kt},v_k$ the images of the derivatives of $\xi_t,h_i$, gives
\[
 v_k\T R[i,j]h_j+h_i\T Y_{ik}J_0R[k,j]h_j
 =\sum_t c_{kt}G_{\xi_t}(\xi,x_j).
\]
For all but at most one $k$, local freedom lets us make $h_i\T Y_{ik}J_0$ nonzero. It annihilates $J_0 h_k$, hence is proportional to $h_k\T$. Thus the off-diagonal entries $f_{kj}$ have a completion of rank at most $2+|\xi|$, using the two coordinates of $R[i,j]h_j$ and the fixed partials of $G$. Taking its alternating part recovers the excluded compression. Hence $H_{ij}=M_2(\LL)$ on the interval and everywhere by homogeneity.

\paragraph{Isolating the partial derivatives.}
Suppose the off-diagonal entries on a fixed list of $n$ observations satisfy a nonzero polynomial relation over $\KK$, using one orientation per pair. Choose a relation of least total degree. For any pair $ij$ on the list differentiate at the reference variable of a fresh $k$ and apply choices on $ik,kj$. Only the derivative of block $ij$ survives, pairing its four formal partials at the tuple with $Y_{ik}J_0Y_{kj}$. These matrices span $M_2(\LL)$, so all partials vanish at the tuple. By minimality they are zero polynomials. The relation is therefore a cube over the perfect field $\KK$, contradicting minimality.

Equality of relation ideals transfers this independence to almost all finite instances. Any complex dependence in one of these graphs descends to a rational relation on the same monomials by clearing the Pfaffian denominator and comparing edge coefficients. A primitive integral relation remains nonzero modulo three and the denominator survives by $M$. This contradicts independence and proves the lemma.
\end{proof}

\subsection{A denominator on a product}\label{sec:productdenom}

To prove local freedom, we will show that its failure makes a nontrivial linear combination of the two rows of each block a rational function of two separate records, one for each index. Full cross rank forces a pole depending on both records. We first show how to choose a denominator that isolates just these poles.

A prime divisor is an irreducible subvariety of codimension one. On a product we call it \emph{mixed} if both projections have dense image. Otherwise it is \emph{one-sided}, the product of a prime divisor on one factor with the other factor, by dimension. In the divisor of a rational function, zeros have positive orders and poles negative orders. The mixed part retains only the mixed terms.

\begin{lemma}\label{lem:productdenom}
Let $B=\KK(\beta)$ be finitely generated over $\KK=\overline{\F}_3$, with algebraic closure $F_b$. Let $X_0,Y_0$ be geometrically integral affine varieties over $B$. For arbitrarily large $m$, suppose $B$ embeds over $\KK$ in a rational function field $\KK(z)$ containing a generic point of $X_0\times Y_0^m$ over $B$. Suppose the coordinates of this point and of $\beta$ have uniformly bounded numerator and denominator degrees in each variable separately.

Let $X,Y$ be normal projective models of $X_0,Y_0$ over $F_b$. For any nonzero rational function $f$ on $X\times Y$ there is a rational function $D\ne0$ with no mixed poles and with mixed zeros precisely at the mixed poles of $f$, with the same multiplicities.
\end{lemma}

\begin{proof}
Write $B_1=B(X_0)$, adjoining one generic row to the fixed data. Over $\overline{B_1}$ every rational map from $Y_0$ to an abelian variety is constant.

Suppose otherwise. The map and target are defined over a finite extension of $B_1$. For large enough $r$, raising the coefficients of the target, group law and map to the power $3^r$ puts them in a finite separable extension $L$ of $B_1$. Composing with the $r$-fold relative Frobenius on the target gives a nonconstant rational map over $L$, since $Y_0$ is defined over $B_1$. Restriction of scalars from $L$ to $B_1$ as in Section~4.6 of~\cite{poonen} now gives a nonconstant map from $Y_0$ to an abelian variety over $B_1$. Over a splitting field the target is the product of the conjugates.

The closures of the images of sums of differences of map values increase and stabilize in dimension, hence stabilize by geometric irreducibility. The stable closure is a positive-dimensional abelian subvariety $A$ over $B_1$. Indeed image closure commutes with field extension by flatness, and over the algebraic closure this is a reduced connected closed subgroup. Thus some fixed power of $Y_0$ admits a dominant rational map to $A$.

By hypothesis adjoining the generic row leaves $m$ jointly generic column points over $B_1$ in $\KK(z)$. Using disjoint groups of these points gives arbitrarily many jointly generic points $a_1,\ldots,a_l$ of $A$ over $B_1$ in one $\KK(z)$. Their projective coordinates retain a uniform individual degree bound by substitution in fixed expressions. Every difference $a_i-a_j$ for $i\ne j$ is generic in $A$, so belongs to no proper abelian subvariety even over an algebraic closure of $\KK(z)$. Indeed all such subvarieties descend to $\overline{B_1}$ by Corollary~3.21 of~\cite{conrad}.

\paragraph{One variable.}
For any variable $t$ of $z$, let $K_0$ be the algebraic closure of the field of the other variables over $\KK$. Represent the $a_i$ by nonzero tuples of polynomials in $t$ over $K_0$ of bounded degree, clearing denominators. All tuples of this degree bound representing points of $A$ over $K_0(t)$ form a locally closed set of coefficients over $K_0$. Substitute in fixed homogeneous equations of $A$ and compare coefficients after clearing denominators. The ambient dimension and the number and degrees of the equations are bounded independently of $z,t,l$ by the degree bounds on the fixed data. Thus the number of irreducible components is uniformly bounded. Intersect successively with the homogenized equations, retaining components already contained and applying B\'ezout's inequality to the others to bound the sum of their degrees. Fix $l$ above this bound.

Two of our tuples lie on the same irreducible component. Let $T$ be the smooth locus of its reduction. Evaluation gives a rational map $T_{K_0(t)}\dashrightarrow A_{K_0(t)}$, which extends to a morphism by Theorem~3.1 of~\cite{milneav}. The closure of its image contains both points since evaluation on the original component is defined at both.

Choose a $K_0$-point of $T$. This smooth integral variety over the algebraically closed field $K_0$ has a pointed Albanese variety $B_2$ and its universal property persists under the separable extension $K_0(t)/K_0$ by Theorems~2.2 and~5.1 of~\cite{achter}. After translation the evaluation map factors through a homomorphism $(B_2)_{K_0(t)}\to A_{K_0(t)}$. Its image is closed and contains the difference of our two points, so the homomorphism is surjective.

The reduced identity component of the geometric kernel descends to $K_0$. Take a complementary abelian subvariety $B_3$ in $B_2$ up to isogeny by Corollaries~3.20 and~3.21 of~\cite{conrad}. Restriction gives an isogeny $(B_3)_{K_0(t)}\to A_{K_0(t)}$. An isogeny admits a reverse isogeny with composite multiplication by a positive integer, even in the inseparable case (see p.~115 of~\cite{milneav}). Under a reverse isogeny over $K_0(t)$ all $a_i$ map into $B_3(K_0)$ since every rational map from the projective line to an abelian variety is constant by Corollary~3.8 of~\cite{milneav}.

Replace $t$ by an independent variable while fixing $K_0$. The images in $B_3$ stay fixed, so composing through $B_3$ gives an isogeny carrying the original $a_i$ to a common positive multiple of their replacements. Repeat one variable at a time in an algebraic closure of the field of two independent variable lists. The uniform component bound applies at every step. The composite isogeny descends to the algebraic closure of the field generated by the two copies of $B_1$ by Theorem~3.19 of~\cite{conrad}. By finiteness, $a_1$ is algebraic over the first $B_1$ and the second variable list. This contradicts genericity since the second list is independent of the first.

\paragraph{The pole divisor.}
Restrict the mixed part of the pole divisor of $f$ to the product of the smooth loci, where it is Cartier. Over $\overline{F_b(X)}=\overline{B_1}$ the geometric generic row and a fixed general $F_b$-row give algebraically equivalent Weil divisors on $Y$. Indeed after shrinking the smooth row locus by generic flatness the closures of the components form flat families of divisors. Since $Y$ is normal, its singular locus has codimension at least two in $Y$. The smooth locus therefore determines the fibre divisors with their multiplicities. For a normal projective variety over an algebraically closed field the classes algebraically equivalent to zero are the points of the dual of its rational Albanese variety (see p.~3880 of~\cite{benoist}). This variety is universal for pointed rational maps to abelian varieties. It is zero here by the first part, so the two fibre divisors are linearly equivalent.

Their difference is already principal over $F_b(X)$. Indeed the corresponding line bundle on the smooth column locus becomes trivial over the algebraic closure. Global sections commute with field extension, and on that locus every regular function is constant by normality and projectivity. A nonzero section over $F_b(X)$ therefore trivializes the bundle. A rational function with the resulting divisor on the generic row gives the required $D$ on the product, since the fixed fibre divisor and any extra divisors over a proper closed subset of $X$ are one-sided.
\end{proof}

\subsection{Proof of local freedom}\label{sec:localfreedom}

\begin{proof}[Proof of \cref{lem:free}]
Suppose the lemma fails. Then, reversing the order if needed, for each $i$ there is a row $l_i$ with first nonzero entry one such that $l_iR[i,j]$ belongs entrywise to $\LL_{ij}$ for every $j>i$. Indeed if all images vanish, use a fixed coordinate row. Otherwise by homogeneity all the images for $j>i$ have columns in one common line. Its normalized annihilator $l_i$ is defined over each $\LL_{ij}$ since the images lie there. It kills every nonconstant basis coefficient of $R[i,j]$.

Fix one $i<j$. Express $l_i$ without $j$ by using another neighbor and moving auxiliaries, and express $l_iR[i,j]$ without the pair $ij$. Keep all auxiliary indices fixed as anchors. On disjoint open intervals about $i,j$ avoiding them we thus have
\[
 l_i=L(\beta,x_i),\qquad l_iR[i,j]=g(\beta,x_i,y_j).
\]
Here $L,g$ are rational, $\beta$ contains $P$ and the anchor blocks, and $x_i,y_j$ each record only the corresponding diagonal block and interactions with the anchors.

Take the affine closures $X_0,Y_0$ of these two point lists over $\mathbb U$. Every infinite sublist is dense in the corresponding variety. Indeed in each degree the rank of a monomial evaluation matrix depends only on the length of the ordered list. A finite list attains the full rank. This also proves irreducibility since some component contains infinitely many terms. For each degree needed to generate the two ideals, take evaluation rows spanning the row space and include the corresponding records in $\beta$. The kernels of these matrices define the two closures over $\KK(\beta)$. Shrink the intervals away from those indices. Over $B=\KK(\beta)$ the varieties are geometrically integral and any finite lists of distinct remaining records are jointly generic on the product. An equation over $B$ at one such tuple holds at all tuples of the same order, a dense set by varying each index in a separate infinite gap. Genericity persists over the algebraic closure $F_b$ of $B$ in $\mathbb U$.

Pass to normal projective models $X,Y$ over $F_b$. A rational function with no mixed poles is a finite sum of products of row and column functions. Indeed after removing one-sided poles and taking smaller affine opens it is regular by normality, hence belongs to the tensor product. Some entry $f$ of $g$ must have a mixed pole. Otherwise the projected rows on any $h$-by-$h$ rectangle have bounded rank, whereas the full cross rank $2h$ makes these $h$ rows independent.

Equality of relation ideals realizes the joint generic tuples with their anchors in finite instances over $\KK(z_e:e\in E)$. Every coordinate is $P$ or an inverse entry and has individual numerator and denominator degrees at most one. Thus \cref{lem:productdenom} gives $D$ whose mixed divisor consists precisely of the mixed poles of $f$ with their multiplicities. Both $D$ and $N=Df$ admit shortest decompositions
\[
 D=p(x)\T q(y),\qquad N=a(x)\T b(y)
\]
with each vector's entries linearly independent over $F_b$. The length $d$ of $p$ is at least two since a single product has no mixed zeros. Work on dense opens of both factors where the vectors are regular, $p,q$ never vanish and all one-sided divisor exceptions are removed. At the generic point of each component of $D=0$ we have $N\ne0$.

\paragraph{Moving a projective frame.}
The image of $[p]$ spans projective $(d-1)$-space and has positive dimension. Select a list $S$ of $d+2$ rows. By joint genericity the first $d+1$ images form a projective frame, meaning any $d$ are independent. Send them to the coordinate points and $[1:\cdots:1]$. Some coordinate ratio $\zeta$ of the last point in this frame is transcendental over $F_b$ since that point is generic even over the preceding ones. It stays transcendental over $\KK_*$. Indeed it is algebraic over a fixed data tuple, whose transcendence degree is unchanged over $\KK_*$, so a transcendence basis including $\zeta$ stays independent.

In almost every instance a representative of $\zeta$ lies outside $\KK$. There is an edge variable whose omission leaves the representative transcendental over the others. This follows since the algebraic closures of sublists of independent variables intersect in the algebraic closure of their intersection, by submodularity of transcendence degree. Replace that variable by a fresh indeterminate and extend to algebraic closures. The new representative lies outside the old algebraic closure by the same intersection property. Taking ultraproducts gives a second embedding $\sigma\colon\mathbb U\to\mathbb V$ into a larger algebraically closed field $\mathbb V\supseteq\mathbb U$. Write primes for its images, so $F_b'=\sigma(F_b)$ and $\zeta'\notin\mathbb U$.

The change $R'-R$ is a scalar in $\mathbb V$ times a matrix over $\mathbb U$ of rank at most two. Indeed all entries have multiaffine numerators and common multiaffine denominator $P$, so changing $z_e$ to $s$ gives \mbox{$R'-R=(s-z_e)(P/P')\partial_e R$}. The derivative has rank at most two by~\eqref{eq:inverse}. Factor it through dimension two in the old field.

Only finitely many $l_i$ can change. Otherwise we are in the common-line case. Choose a fixed entry of $R[i,j]$ outside $\LL_{ij}$ by homogeneity. On $h$ changed rows against $h$ columns the $2^{h^2}$ square-free products of these entries are independent over $\KK$ by separating pairs. Yet $l_i,l_i'$ are independent at each changed row. Solving the two projection equations after subtracting the change expresses every entry by bounded-degree rational functions of $O(h)$ scalars, namely the old and new records, anchors, change factors and common scalar. Clearing the $h^2$ denominators once gives polynomials of degree $O(h^2)$ in $O(h)$ scalars, spanning dimension at most $(O(h^2))^{O(h)}=2^{O(h\log h)}$, a contradiction.

\paragraph{Comparing the two decompositions.}
Extend the old records by both factors of the derivative at each position. For columns also include all old blocks from $S$. Call the enlarged records $u_i,v_j$. The shifted records $x_i',y_j'$ are functions of $u_i,v_j$ respectively over $\mathbb V$, using the factors at the anchors as coefficients. The shift gives
\begin{align*}
 f'(x_i',y_j')&=f(x_i,y_j)+C(u_i,v_j) &&(l_i'=l_i),\\
 f'(x_i',y_j')&=g_i(v_j) &&(i\in S),
\end{align*}
where $C$ is bilinear after including the product of $l_i$ with the row factor in $u_i$, and $g_i$ is linear. For $i\in S$ we use $l_i'$ on the full old blocks plus the change, whether or not $l_i'=l_i$.

On each side take an irreducible closure component carrying an infinite dense sublist of enlarged records, using unchanged rows outside $S$. These components are defined over $\mathbb U$ since they have dense sets of $\mathbb U$-points. Choose normal projective models $X_*,Y_*$ over $\mathbb U$ and extend scalars to $\mathbb V$. The maps to both old and primed factors are dominant. Indeed for either embedding, every infinite sublist of the original points stays dense after field extension, as monomial evaluation ranks are unchanged. The two equations therefore hold as rational identities on the product and on the column variety, respectively.

On this product $D'$ and $D$ have the same mixed divisor. Indeed $f'-f=C$ has no mixed poles. A mixed divisor maps to a dense set or a divisor under either product map, since its generic point lies over the generic point on each side, where fibre dimensions are minimal. In the divisor case orders multiply by a common ramification index. Thus $D'/D=\lambda(u)\mu(v)$ for nonzero rational functions on the two factors. To see this, restriction to two general slices recovers the orders at all one-sided components, and dividing them out leaves a function without divisor on a normal projective variety.

Dominant pullback preserves linear independence. Shortest decompositions of a tensor differ by a change of basis since contraction on either side recovers the span on the other. Hence for an invertible $H$ over $\mathbb V$,
\[
 p'(x')=\lambda Hp(x),\qquad q'(y')=\mu H\ipt q(y).
\]
Put $\widehat a=a'(x')/\lambda$ and $\widehat b=b'(y')/\mu$. Then
\[
 \widehat a(u)\T\widehat b(v)=N(x,y)+D(x,y)C(u,v).
\]
Each list on the left is independent, so its entries are linear combinations over $\mathbb V$ of the functions on its side on the right. Thus both lists are regular on dense opens of $X_*,Y_*$ defined over $\mathbb U$ where all coordinates of the enlarged records $u,v$ are regular and the old records $x,y$ lie in the old opens.

\paragraph{The selected rows.}
Write $Q$ for the projective closure of the image of $[q]$, so $H\ipt Q=Q'$. For $i\in S$ put $\xi=H^{-1}p'(x_i')$. On the enlarged column open, the second formula for $f'$ and $N'=D'f'$ give after cancelling $\mu$
\[
 a'(x_i')\T\widehat b(v)=\xi\T q(y)g_i(v).
\]
We show that $[\xi]$ is defined over $\mathbb U$.

Suppose otherwise. Some component of the hyperplane section $\xi\T w=0$ on $Q$ over $\mathbb V$ is not defined over $\mathbb U$. Indeed on the normalization, if every divisor component were defined there, every automorphism over $\mathbb U$ would preserve the divisor with multiplicities. The transformed linear section would be proportional to the original by projectivity and normality, so $[\xi]$ would be fixed by nondegeneracy and thus defined over the algebraically closed field $\mathbb U$. Components over the exceptional locus of normalization are already defined over $\mathbb U$ since this fixed proper closed set contains only finitely many divisors upstairs.

Take $w$ generic on a moving component over $\mathbb V$. It is generic on $Q$ over $\mathbb U$, since otherwise the component would be a component of a proper closed set over $\mathbb U$. Put $w'=H\ipt w$ (the prime here denotes this transformation). The pair $(x_i',w')$ is generic over $F_b'$ on a component of the incidence $p'(x')\T w'=0$ in the row open times $Q'$. Indeed $x_i'$ is generic and $w'$ adds $\dim Q'-1$ dimensions. Every component of this incidence dominates both factors, since a one-sided component would contradict nonvanishing of $p'$ or nondegeneracy of one of the two images. In particular $w'$ is generic over $F_b'$.

At this $w$ consider the two spans
\[
 \langle a(x):p(x)\T w=0\rangle,\qquad
 \langle b(y):[q(y)]=w\rangle,
\]
using all points on all geometric components in the chosen opens over a common algebraically closed overfield. The dot pairing has the same rank $\rho$ here as for the primed spans at $w'$, by transport of generic points. Form the corresponding spans on the enlarged records, using $\widehat a,\widehat b$ with the old conditions at $w$.

We claim that the enlarged spans lie in the primed spans at $w'$. The maps to the primed factors may be undefined on these fibres, so we express containment by closed conditions. Take the closures over $F_b'$ of the sets
\[
 (z,c\,a'(x'))\quad\text{with }p'(x')\T z=0,\qquad
 (z,c\,b'(y'))\quad\text{with }[q'(y')]=z
\]
for $z\in Q'$ and arbitrary scalars $c$. At $z=w'$ the fibres are contained in the corresponding primed spans. Indeed taking image closure commutes with restriction to the generic point and scalar extension by flatness, and the spans are closed. For variable $w\in Q$, the pairs $(H\ipt w,\widehat a(u))$ and $(H\ipt w,\widehat b(v))$ satisfy these closed conditions on the respective enlarged record incidences. This holds on dense opens by the change of basis formulas, hence throughout by regularity. Indeed every component of the row incidence dominates the record space as above, and the column incidence is a graph.

On these fibres $D=0$, so the pairing of the enlarged records equals $N=a\T b$. It realizes rank at least $\rho$. Indeed at $w$ generic over $\mathbb U$ each geometric branch of the old row and column fibres has generic record $x$ or $y$ over $\mathbb U$, by the same incidence dominance. The images of the enlarged opens contain dense opens over $\mathbb U$, so general points of every branch lift. We can therefore lift a nonzero minor of order $\rho$. Since the enlarged spans are contained in the primed spans and attain their pairing rank, the enlarged column span surjects onto the primed column span modulo the right radical.

But $a'(x_i')$ lies in the primed row span and annihilates the enlarged column span by the formula with $\xi$. Hence it annihilates the primed column span. Take $y'$ generic on a component of the geometric fibre of $[q']$ over $w'$, even after adjoining $x_i'$. It adds $\dim Y-\dim Q$ dimensions, and $w'$ is recovered from $y'$. Thus $(x_i',y')$ is generic on a divisor of $D'=0$ over $F_b'$, where $N'\ne0$, a contradiction.

All selected points $[p'(x_i')]$ are therefore defined over $\mathbb U$ after the same projective change of basis. Their frame ratio $\zeta'$ lies in $\mathbb U$, contrary to its construction.
\end{proof}

\section{Comparing alternating forms on pairs}\label{sec:forms}

We use Pfaffians to compare the ordinary inverse with inverses for characters of unbounded order.

\begin{lemma}\label{lem:forms}
Fix $s,d,n$. Let $R_1,\ldots,R_d$ be alternating matrices on sufficiently many paired coordinates over a field $F_0$ of characteristic zero. Suppose the entries of the blocks $R_1[i,j]$, $i<j$, are jointly algebraically independent over $\Q$. Let $\mathcal V\subseteq F_0^d$ be a subspace of dimension $s$ containing $\1$ and no nonconstant indicator vector. Suppose
\begin{equation}\label{eq:paired}
 (\pf R_j[I,I])_{j=1}^d\in\mathcal V
 \quad\text{for every union $I$ of pairs}.
\end{equation}
On some $n$ pairs there are block diagonal matrices $X_j$ over $F_0$ whose two-by-two diagonal blocks all have determinant $\delta_j\ne0$ such that, on restriction to those pairs,
\[
 \rk(R_1-\delta_j^{-1}X_jR_j X_j\T)\le4(s-1)d
 \qquad(1\le j\le d).
\]
\end{lemma}
\begin{proof}

We first choose a finite sample on which we can apply linear maps to the blocks of each pair independently. The Pfaffians on whole positions will then determine traces around short cycles.

\paragraph{Simultaneous choices.}
Write $N$ for the number of positions. Let $K(G)$ be generated over $\Q$ by a basis of $\mathcal V$, all diagonal blocks and all blocks meeting a set $G$ of positions. For $i,j\notin G$ distinct let $b_{ij}(G)$ be the dimension over $K(G)$ spanned by monomials of degree at most two in the $ij$ blocks of all matrices, including $1$.

We seek $l=2n+4s+4$ positions $D$ disjoint from $G$. For each pair $ij$ in $D$ require $1$ and the four entries of $R_1[i,j]$ to be linearly independent over $K(G)$ and $b_{ij}(G)=b_{ij}(G\cup(D\setminus\{i,j\}))$.

Choose $p$ uniformly from $0,\ldots,P-1$ and disjoint uniform sets $G,D$ of sizes $p(l-2),l$. Conditional on $p$ and a uniform pair $ij$ in $D$, the two sets in the dimension test are uniform sets avoiding $i,j$ of sizes $p(l-2),(p+1)(l-2)$. The dimension can only drop and is at most $\binom{4d+2}2$. Averaging over $p$ telescopes, so the expected total drop is $O_{d,l}(1/P)$. Choose $P$ making this below $1/2$. For fixed $G$, each failure of linear independence outside $G$ expresses one ordinary entry via the other three over $K(G)$. By algebraic independence there are at most $\operatorname{trdeg}_{\Q} K(G)=O_{d,l,P}(N)$ failures, hence $o(1)$ in expectation inside $D$. Thus some sample passes both tests.

For each pair in $D$ take a monomial basis starting with $1$ over $K(G)$. Products of one basis member per pair are independent since each basis stays independent after adjoining all other pairs. We can therefore apply $K(G)$-linear maps from the individual monomial spaces to $F_0$ killing $1$ simultaneously on chosen pairs. Apply them to~\eqref{eq:paired} via annihilators of $\mathcal V$ over $K(G)$.

\paragraph{Traces.}

Let $H_{ij}$ consist of the tuples of images of the $ij$ blocks under one such map, right multiplied by $J_0$ as in \cref{sec:generic}. It projects onto $M_2(F_0)$ at coordinate one, and $H_{ji}=\adj H_{ij}$. On vertex-disjoint cycles of length three or four, apply the maps on their edges to the Pfaffian on their union. Every surviving term uses each edge once since the maps kill $1$ and each position has two slots.

Orient each cycle and write its edge factors in cyclic order. Regrouping their endpoints by position costs a fixed sign. At each position the two orders of the incoming and outgoing slots have opposite signs, given by $(J_0)_{ab}$ for incoming slot $a$ and outgoing slot $b$. Summing over these orders thus inserts $J_0$ between successive block images and takes the trace around each cycle. Up to a common sign the result is the product of the cyclic traces. Applying this to any subfamily gives all subproducts in $\mathcal V$.

Whenever all subproducts of $s$ vectors belong to $\mathcal V$, one vector is constant. Indeed, starting with $\1$, the span of subproducts stops growing at some step. It then contains every power of that multiplier, so interpolation would give a nonconstant indicator unless the multiplier is constant. Delete the vertices of a maximal disjoint family of triangles and quadrilaterals admitting nonconstant trace, at most $4(s-1)$ positions.

\paragraph{Changing coordinates.}
Each projection of $H_{ij}$ is now an isomorphism onto $M_2(F_0)$. Indeed the triangle trace $\tr(ABC)$ for $A\in H_{ij},B\in H_{jk},C\in H_{ki}$ is common to all coordinates. Taking $C_1=I_2$ and lifting bases in the first two spaces gives a nonsingular pairing matrix at every coordinate. Thus the lifted bases project to bases everywhere, and a tuple zero at coordinate one vanishes everywhere by the same nondegenerate pairing. Moreover $H_{ij}H_{jk}\subseteq H_{ik}$ for distinct indices. Compare $AB$ to the lift of $A_1B_1$ by closing both with two steps through a fourth position. Their traces agree by the quadrilateral and triangle identities, and the closing products span every matrix at each coordinate.

Fix an anchor $o$ and lift $I_2$ to $D_i\in H_{io}$. Multiplication by $D_i$ sends $H_{oj}$ onto $H_{ij}$, so each component is invertible. Its reverse $\adj D_i$ is its inverse, since their product acts as the identity on $H_{ij}$ by uniqueness of lifts. Hence $\det D_i=\1$ coordinatewise. The spaces $D_i^{-1}H_{ij}D_j$ away from $o$ contain the identity and multiply along triples, so they coincide in a unital algebra. Its projections are algebra isomorphisms. Every $F_0$-algebra automorphism of $M_2(F_0)$ is conjugation (take a nonzero vector in the image line of the transformed $E_{11}$ and apply the transformed $E_{21}$ to obtain a basis). Consequently for each coordinate $a$ there are matrices $X_{a,i}$ of common determinant $\delta_a\ne0$ such that the lift of $W$ in $H_{ij}$ has component $X_{a,i}^{-1}W X_{a,j}$. Indeed if conjugation from the first coordinate to $a$ uses $L_a$, take $X_{a,i}=L_a^{-1}D_{i,a}^{-1}$ with $L_1=I_2$.

\paragraph{Individual coordinates.}

On $n$ remaining positions away from $o$ put $X_a=\diag_i X_{a,i}$ and $B_a=\delta_a^{-1}X_aR_aX_a\T$. We claim their Pfaffian tuples belong to $\mathcal V$ on every even set of individual coordinates. Complete the set to whole positions and pair the unused slots. For each such pair $i,j$ insert the corresponding matrix unit $W$ times a separate indeterminate in block $ij$, maintaining alternation. The coefficient using every insertion is the desired Pfaffian up to sign. On whole positions the congruence and scaling cancel. Before congruence the insertion is $\delta_a X_{a,i}^{-1}W X_{a,j}\ipt$, which times $J_0$ is the lift of $WJ_0$.

Each unused slot is at a different position. For each insertion take a separate spare position $k$ and lift $WJ_0,I_2$ on $ik,kj$. Include the spare pairs in the Pfaffian before congruence and apply the maps on all these steps. Both slots at each spare pair are forced. If the two block images before multiplication by $J_0$ are $U,V$, the two orders at $k$ give $U_{r1}V_{2t}-U_{r2}V_{1t}=(UJ_0V)_{rt}$ for slots $r,t$, up to a common sign, since moving the two adjacent spare slots past other slots preserves sign. As $(UJ_0V)J_0=(UJ_0)(VJ_0)$, this inserts exactly the required block. Thus~\eqref{eq:paired} gives the claim.

By alternating multilinearity the same holds on even lists of vectors. Choose a maximal family of vector pairs with nonconstant tuples of pairings, mutually orthogonal between pairs under every $B_a$. Their Pfaffians factor, so the subproduct argument gives fewer than $s$ pairs. On their common orthogonal complement all forms agree by maximality. Its codimension is at most $2(s-1)d$, so differences from $B_1=R_1$ have rank at most $4(s-1)d$.
\end{proof}

\section{The weighted comparison}\label{sec:weighted}

To prove \cref{lem:comparison} we compare characters on the weighted graph itself. Only the ordinary inverse needs a contraction.

\paragraph{Order of choices.}
With the notation of \cref{sec:packing}, put
\[
 b=4r_*+4,\quad a=2(4b+9),\quad m_0=m+q,\quad
 N=3m_0+a(2m_0d_*+q+3m_0).
\]
Take $N_0$ sufficient in \cref{lem:forms} for $n=N$, $s\le k$, $d\le d_*$. Take $\ell$ large enough to reserve $m_0$ triples and apply \cref{lem:generic} to the rest for $N_0$ observations. This fixes $\ell$ before $C,D_0$.

For fixed $C,D_0$ take counterexamples with $\eta W/L\to\infty$. In units of $L$ reduce as in \cref{sec:matrices}, keeping the notation. Inverse entries on the triples and $V_L$ admit reduction by the hole price bounds. Ordinary cross minors on disjoint triple lists survive by bounded linkage cost.

\paragraph{Constants.}
Use the subfield $\mathbb{E}$ represented by rational functions of $y_e=z_e t^{c_e}$ over $\C$ with no separate dependence on $t$. It contains the reduced inverse entries and is closed under logarithmic derivatives $z_e\partial_e$ for arbitrary edge sequences. Their common constants form precisely the ultraproduct $\C_*$ of the complex constants.

Indeed the leading coefficient of a nonzero representative is the ratio of the least-cost parts of numerator and denominator in the $z_e$. If nonconstant, some logarithmic derivative detects it without raising valuation. Thus for a nonzero constant class this coefficient is scalar in almost all instances, forcing equal costs by proportionality. Subtract these scalars. A nonzero remainder would have strictly positive valuation, contradicting the same argument. Derivations extend uniquely to algebraic extensions. A new constant would have constant minimal polynomial coefficients by differentiation, impossible since $\C_*$ is algebraically closed by taking roots coordinatewise.

\subsection{Independence after reduction}

Retain $M$, the shifts on the $\ell$ pairs of positions and both halves of one linkage for each required pair of terminal lists. Protect the two positions of each triple. The number of matchings and their total $d$-value are bounded. Apply \cref{sec:tight}. The triples and their linkages survive in the contraction. Outside the $m_0$ reserved triples use \cref{lem:generic} to choose $N_0$ observations with independent off-diagonal blocks there, fixing their indices along the ultrafilter.

We claim the corresponding weighted entries of $R[i,j]$, $i<j$, are algebraically independent over $\Q$ in $\mathbb{E}$. Suppose a nonzero polynomial of degree $p$ vanishes on them. Clear with $(\pf K_1)^p$. The valuation tends to infinity, and each term uses exactly $p$ matchings, each perfect or missing two protected vertices.

Keep only terms using retained edges and having all tight brackets in~\eqref{eq:d} zero. Each edge multiset fixes its cost exponent and the sum of the nonnegative brackets for each tight set $D$, since
\[
 |Y\cap\delta(D)|+|H_Y\cap D|-1=|D|-1-2|Y[D]|
\]
with $Y[D]$ the internal edges. Thus we keep whole coefficients. The estimates in \cref{sec:tight} on slacks, nontight prices and price-weighted nontight crossings and the two hole prices bound all surviving cost exponents. Hence in almost all instances every retained coefficient vanishes. Set $t=1$ in this identity on the filtered Pfaffian ratios. The reference monomial preserves the denominator.

\paragraph{Interior factors.}
Order the maximal tight sets and the remaining singletons as odd blocks in reference pairs, ports first. Reorient edge variables by signs as needed. In a block $D$ let $Z_{D,u}$ be the signed sum of retained interior matching monomials missing $u$ with zero tight descendant brackets, counting $u$ as a hole. Include the sign of moving $u$ to the front, and take $1$ on a singleton. A full term has one crossing per block. An exposed port leaves an even interior and no crossing. Thus the filtered Pfaffian equals the contracted Pfaffian with adjacency variables
\[
 y_{DE}=\sum_{uv:\,u\in D,\,v\in E} z_{uv}Z_{D,u}Z_{E,v}
\]
summing retained crossings in block order. Indeed moving even interiors past other vertices adds no sign. At two exposed ports $v,w$ in blocks $D,E$, the filtered inverse entry equals $Z_{D,v}Z_{E,w}$ times the contracted entry. The complementary signs agree since ports come first and all preceding blocks are odd.

Each interior sum used is nonzero, by a retaining witness or the reference interior and distinct monomials. Specialize all interior variables to complex constants keeping these sums nonzero. The $y_{DE}$ are now nonzero linear forms on disjoint sets of crossing variables, hence independent. Parallel edges in the ordinary contracted matrix enter only through their sum. The identity, with nonzero constant scalings on individual entries, contradicts the contracted independence over $\C$.

\subsection{Sums of bounded cost}

Fix the size and indexing of $F'$ along the ultrafilter. For each index the minimum cost in the current graph, $+\infty$ if unattained, stays bounded or tends to infinity. In each instance let $S$ consist of the sums at the bounded indices. All sums outside $F'$ cost at least $W/L$ in scaled units, so the minimum cost outside $S$ tends to infinity. In almost all instances, in original units,
\[
 0\in\mathcal S_{\le 2L}\subseteq S\subseteq\mathcal S\subseteq F'.
\]
Take a finite quotient of $\Ga$ injective on $S\cup(F'-z)$ by reducing the free coordinates modulo a sufficiently large integer. Its complex character table has orthogonal columns. For each $u\in(F'-z)\setminus S$ choose $|S|+1$ rows forming a nonsingular matrix on $S\cup\{u\}$. On $S$ they have a unique linear relation up to scale, which fails at $u$. Discard rows with zero coefficient. Dividing the remaining characters by one of them only rescales the columns.

Pull these families back to $\Ga$. In $\Phi(x)=(\chi(x))_\chi$ take the trivial character first, then all distinct nontrivial characters in their union. Each family contains the trivial character, so $d\le1+k|S|\le d_*$. The relation for $u$ gives $\Phi(u)\notin\Phi(S)$, proving~\eqref{eq:separate}.

\paragraph{Paired Pfaffians.}
Fix the index sets of these families along the ultrafilter. Their relations remain unique up to scale over $\C_*$ by nonvanishing minors. In $\mathbb{E}$ put
\[
 P=(\pf K_\chi)_\chi=\sum_{x\in S}p_x\Phi(x),
 \qquad \mathcal V=P^{-1}\spn_{\mathbb{E}}\{\Phi(x):x\in S\}
\]
using coordinatewise multiplication. Here $p_x$ collects the terms of $\pf K_1$ with sum $x$. Terms outside $S$ vanish on reduction. The $p_x$ are independent over $\C_*$ since each has a bounded-cost monomial and their supports are disjoint. Every coordinate of $P$ has valuation zero.

Thus $\1\in\mathcal V$ and $s=\dim\mathcal V\le |S|\le k$. For an indicator vector $v\in\mathcal V$ and any of the relations $(c_\chi)$,
\[
 0=\sum_\chi c_\chi v_\chi P_\chi
   =\sum_{x\in S}p_x\sum_\chi c_\chi v_\chi\chi(x)
\]
since $Pv$ lies in the span of $\Phi(S)$. By independence of the $p_x$, $(c_\chi v_\chi)$ is a relation on $S$, hence proportional to $(c_\chi)$. Since all $c_\chi$ in the family are nonzero, $v$ is constant on it. All families share the trivial character, so $v$ is constant throughout.

For a union of observations, restoring their reference edges preserves sum and cost. Consequently~\eqref{eq:inverse} gives~\eqref{eq:paired} on the $N_0$ observations, since discarded sums again have divergent costs. Apply \cref{lem:forms} on these observations to get $N$ pairs and matrices $X_\chi$ of common block determinant $\delta_\chi$.

\subsection{A calculation on a kernel}\label{sec:kernel}
Fix a character $\chi$ and restrict the inverses to a bounded list of vertices with bounded hole prices. For a matrix $T$ of columns on two copies of the list, over $\mathbb{E}$ or an algebraic extension, put
\[
 H=\diag(R,-R_\chi),\qquad
 Z=HT=\begin{pmatrix}U\\-V\end{pmatrix},\qquad
 D_\chi=T\T Z,\qquad W_\chi=\ker D_\chi .
\]
A dot denotes any logarithmic edge derivative. If $\dot T=0$, differentiate $D_\chi w=0$ for $w\in W_\chi$ and pair with $W_\chi$. Thus $T W_\chi$ is isotropic for $\dot H$. Each inverse derivative has rank at most two by~\eqref{eq:inverse} and reduction of minors, even when the edge lies elsewhere. Hence $\dot H$ has rank at most four and $\dot Z|_{W_\chi}$ has rank at most two by factoring out the radical. For $e=xy$ of bounded absolute cost with both ends present, isotropy and cancellation of $y_e$ give
\begin{equation}\label{eq:wedge}
 U_x\wedge U_y=\psi_e V_x\wedge V_y\quad\text{on } W_\chi,\qquad
 \psi_e=\chi(\gamma_e).
\end{equation}

Consider a triple $I=(v,i,j)$ with center $v$. Suppose~\eqref{eq:wedge} applies to both edges and the three rows of $U[I]$ are independent on $W_\chi$. The two planes meet in the line of $U_v$, so $U_v=f_vV_v$ there for some $f_v\ne0$. The wedges give $V[I]=N' U[I]$ there with $N'$ lower triangular of diagonal $(1/f_v,f_v/\psi_{vi},f_v/\psi_{vj})$.

For each further derivative suppose we can restrict to columns of $T$ fixed by it, preserving the rank of the corresponding principal submatrix of $D_\chi$ and independence of the three rows on the resulting kernel. Padding with zeros embeds this kernel in $W_\chi$ since the retained rows span all rows. Thus the same $N'$ works. On the restricted matrices write $V[I]-N'U[I]=L'D_\chi$ on all columns. Differentiate and restrict to the kernel. Since $\dot D_\chi=T\T\dot Z$, the rows of $\dot N'U[I]$ lie in the row span of $\dot Z$ there. Independence gives $\rk\dot N'\le2$, forcing $\dot f_v=0$ by the diagonal. Consequently $f_v\in\C_*^\times$.

We may now append the column $\mathbf e_v^1+f_v\mathbf e_v^2$ to $T$, where superscripts denote the two copies. Its pairing with $T$ kills $W_\chi$, hence lies in the row space of $D_\chi$. Subtracting a combination of old columns clears the pairing, so alternation gives no rank increase. The old kernel embeds by zero padding. For another such triple the edge derivatives still fix the appended column, so~\eqref{eq:wedge} gives the same ratio on the enlarged kernel by restriction to the old one. Thus we may append all these centers in succession.

\subsection{Choosing the centers}
On the $N$ observations from \cref{lem:forms}, divide $X_\chi$ by a common square root of $\delta_\chi$ and denote the result by $X$. Work in one algebraic extension for all characters. Use $T=\left(\begin{smallmatrix}E\\ EX\T\end{smallmatrix}\right)$ where $E$ includes these observation coordinates into the full list of triple vertices. Then $D_\chi=R-XR_\chi X\T$ on the observations has rank at most $r_*$.

For each derivative $P_0=\dot X X^{-1}$ is blockwise traceless and $\rk(P_0R+R P_0\T)\le b$. Indeed $\rk\dot D_\chi\le2r_*$ by differentiating a rank factorization. Each inverse derivative costs at most two in rank, and replacing $XR_\chi X\T$ by $R$ in the two other terms costs at most $2r_*$.

From $a$ nonzero blocks of $P_0$ take two disjoint lists of $j=4b+9$ blocks each. In each cross cell $Y\mapsto P_{0,i}Y+Y P_{0,l}\T$ is nonzero, since otherwise $P_{0,i}$ would be scalar and hence zero. A rank factorization on the rectangle and the $P_0$ blocks use at most $(4b+8)j$ scalars. These and three ordinary entries per cell determine the fourth, contradicting transcendence degree $4j^2$ over $\Q$. Thus fewer than $a$ blocks change.

\paragraph{A common kernel.}
The reserved triples have bounded edge costs by the shift and hole price bounds. Omit the at most $2m_0d_*a$ observations where their edge derivatives change any $X$. Stack all $D_\chi$ above the $3m_0$ reserved rows of $U$. Delete up to $a$ observations whenever this lowers the stacked rank, restricting each $D_\chi$ on both axes. At most $q+3m_0$ steps leave at least $3m_0$ observations.

The reserved rows are independent by linkage. On $\bigcap_\chi W_\chi$ a row basis omits at most $q$ of them, leaving $m$ intact triples with centers $A$. For any derivative omit the observations where it changes $X$ for the given character. By rank stability, column restriction is injective on the stacked row space. Thus it preserves the rank of $D_\chi$ and independence modulo its rows. By alternation the retained rows span its row space, so both properties persist on the principal restriction. Apply \cref{sec:kernel} and restrict to the appended columns to obtain $f_v\in\C_*^\times$ with
\begin{equation}\label{eq:center}
 \rk\big(R[A,A]-\diag(f_v) R_\chi[A,A]\diag(f_v)\big)\le r_* .
\end{equation}

\subsection{Marking vertices and testing disjoint strips}\label{sec:comparison}
Restart with just the columns $\mathbf e_v^1+f_v\mathbf e_v^2$ on $A$. Now $U=R[:,A]$ and every derivative fixes $T$. Lift a column basis of $\bigcap_\chi W_\chi$ to representatives $Q$ in each instance. We need the kernel equations only after reduction.

For each strip in condition~1 of \cref{lem:comparison} and each layer take the $q+1$ candidate triples from \cref{y:thm:main}. Mark the center of a candidate $I$ minimizing $\nu_3(U[I]Q)$. Along any sequence of such strips the candidate rows are jointly independent by bounded linkage cost. Restriction to the common kernel loses at most $q$ dimensions, so one triple survives and the minimum stays bounded. Thus every sequence of marks has a defining triple with independent rows on every $W_\chi$ and bounded edge costs by \cref{sec:tight}.

For each mark and character choose $f_v\in\C^\times$ maximizing $\nu((U_v-f_vV_v)Q)$ in each instance. At most one scalar can cancel the least term of a nonzero row against another. Along any sequence of marks \cref{sec:kernel} supplies a solution in $\C_*^\times$ on $W_\chi$. Thus the maximizing errors vanish on reduction. Since $U_vQ\ne0$, uniqueness on the common kernel identifies the chosen scalars with this solution. Appending the columns gives~\eqref{eq:center} on any bounded list of marks.

Set $\rho_{v,\chi}=f_v^{-1}$. If condition~2 fails in almost all instances, more than $q/2$ disjoint incorrect strips give $r_*/2+1$ violations in one coordinate. Keep only these strips and $M$. After clearing Pfaffian denominators the vanishing minors on the ends have valuation tending to infinity. Deleting edges cannot lower it since the $f_v$ are scalars. The reference monomial keeps denominators at valuation zero, so the rank bound survives.

Each remaining strip $P$ is a component with a unique perfect matching and a unique matching missing its ends $u,v$. Thus $R_{uv}$ is nonzero after reduction by the cost bound and $(R_\chi)_{uv}/R_{uv}=\chi(\gamma(P\setminus M))$. Violation of~\eqref{eq:end} gives $f_uf_v\chi(\gamma(P\setminus M))\ne1$ in $\C_*$. Each strip therefore gives a nonzero alternating block of order two in the difference in~\eqref{eq:center}. These blocks give rank $r_*+2$, proving \cref{lem:comparison} by contradiction.\qed

\section*{Acknowledgment of AI assistance}
We used OpenAI Codex to develop and check proofs, including the comparison of matchings at fixed holes. We also used it to draft and revise the manuscript. Google Gemini suggested using the structure theorem for finitely generated abelian groups to construct the finite group in \cref{sec:bip}.

\enlargethispage{\baselineskip}
\section*{How this work began}

In a group chat about AI, \href{https://chaoxu.prof/}{Chao Xu} told us that AI had solved every problem he cared about except \emph{Exact Matching}. Once someone solved that one, he said, he would take a permanent vacation from mathematics.

The three of us decided to help. Ruijia set up a GitHub repository. Each of us ran our own AI agents, and we shared our results there. When we showed Chao our result on $F$-avoiding perfect matchings, he recognized its significance and helped us write this paper.

We still owe Chao that vacation.

\clearpage
\begingroup
\small\raggedright
\bibliographystyle{abbrvurl}
\bibliography{references}
\endgroup
\end{document}